\documentclass[3p,12pt]{elsarticle}
\usepackage{booktabs}
\usepackage[fleqn]{amsmath}
\usepackage{cases}
\usepackage{multirow}
\usepackage{xcolor}
\usepackage[normalem]{ulem}
\usepackage{tabularx}
\usepackage{siunitx}
\usepackage{comment}
\usepackage{algorithm}
\usepackage{algpseudocode}
\usepackage{algorithmicx}
\usepackage{grffile}
\usepackage{rotating}
\usepackage{lineno}
\usepackage{xurl}
\usepackage{hyperref}
\hypersetup{hidelinks}
\usepackage{graphicx,enumerate,subfigure}
\usepackage{amssymb}
\usepackage{bm,amsmath}
\usepackage{caption,color,xcolor}
\usepackage{subeqnarray}
\usepackage{multirow}
\usepackage{lscape}
\usepackage{rotating}
\usepackage{graphics}
\usepackage{float}
\usepackage{flafter}
\usepackage{placeins}
\usepackage{threeparttable}
\usepackage{soul}
\usepackage{enumitem}
\usepackage{tikz}
\usetikzlibrary{arrows.meta,shapes.geometric,positioning}

\usepackage[percent]{overpic}

\usepackage[capitalize]{cleveref}

\floatname{algorithm}{Algorithm}
\biboptions{numbers,sort&compress} %
\journal{XXX}

\makeatletter
\let\originalps@pprintTitle\ps@pprintTitle
\def\ps@pprintTitle{%
  \originalps@pprintTitle
  \let\original@oddfoot\@oddfoot
  \def\@oddfoot{\original@oddfoot\unskip}%
  \let\@evenfoot\@oddfoot
}
\makeatother

\newcounter{bla}

\hypersetup{
  colorlinks=true,
  citecolor=blue,
  linkcolor=blue,
  urlcolor=blue,
  filecolor=blue
}

\begin{document}

\begin{frontmatter}
\title{Adjoint shape optimization of VLEO satellites for drag reduction in multi-species rarefied gas flows}
 \author{Yanbing Zhang} 
 \author{Ruifeng Yuan} 
 \author{Lei Wu\corref{mycorrespondingauthor}}
 \cortext[mycorrespondingauthor]{Corresponding authors:}
 \ead{wul@sustech.edu.cn}

\address{Department of Mechanics and Aerospace Engineering, Southern University of Science and Technology, Shenzhen 518055, China}

\begin{abstract}
An adjoint method is developed for drag reduction of very-low-Earth-orbit satellite bodies immersed in mixed flows of \(\mathrm{N_2}\), atomic O, and \(\mathrm{O_2}\). The rarefied gas flow is described by the simplified Boltzmann equation with Cercignani--Lampis boundary condition, which is solved using the general synthetic iterative scheme. Drag--volume Pareto fronts are obtained under different wall conditions using the \(\varepsilon\)-constraint method, subject to constraints on overall length, maximum radius, and slenderness ratio.
It is found that (1) these fronts exhibit a common knee point at which both the lower bound on maximum radius and the slenderness-ratio limit are active. 
(2) A lower tangential momentum accommodation coefficient favors axial elongation and profiles with a narrower forebody and a fuller afterbody. (3) Atmospheric altitude alters the partitioning of drag between pressure drag and skin-friction drag, thereby changing the optimal radial profile. Species-resolved drag contributions also depend on geometry and wall accommodation effects, and these contributions grow in importance for satellites of large volume. These findings can inform the design of very-low-Earth-orbit satellite bodies, as the optimized configurations reduce drag by approximately 30--41\% relative to the initial capsule.
\end{abstract}


\end{frontmatter}


\section{Introduction}

Very low Earth orbit (VLEO) satellites offer performance and cost advantages for Earth observation and communications~\cite {virgilillop2014vleo,isispace2025leo2vleo}, as their proximity to the ground yields finer spatial resolution for a given aperture, lower latency and path loss, and hence reduced transmit power~\cite {crisp2020benefits,bacon2016skimsats,luo2024communications}.
Sustained operation of VLEO satellites requires  drag reduction for limiting propellant consumption and extending mission lifetime~\cite{crisp2020benefits}. 

Predicting aerodynamic forces of VLEO satellites requires kinetic theory~\cite{bird1994molecular,cercignani1988boltzmann}. Free-molecular models have been used to analyze the effects of geometry and gas--surface interactions on satellite drag~\cite{zhou2010aerodynamics} and, in combination with genetic algorithms, to optimize satellite shapes~\cite{jiang2026shape}. Using direct simulation Monte Carlo (DSMC), Wang \textit{et al.}~\cite{wang2022vleo} reported drag reductions of approximately 10\% through satellite shape modification. Walsh \textit{et al.}~\cite{walsh2021drag} combined DSMC with surrogate-based optimization to examine the drag--volume tradeoff and showed that intermolecular collisions can affect the preferred profiles. However, the number of samples required to cover the design space at a fixed resolution grows exponentially with the number of design variables~\cite{tang2022adaptive}. Generating these samples through three-dimensional (3D) kinetic simulations incurs substantial computational cost.

Adjoint methods can reduce the cost of gradient evaluation by obtaining sensitivities to all design variables from a single adjoint solution for each objective~\cite{jameson1988design}. For rarefied flows, adjoint optimization methods based on the Bhatnagar--Gross--Krook (BGK) equation or DSMC have been developed recently~\cite{sato2019topology,guan2023topology,yuan2024design}. Especially, body-fitted adjoint formulations have enabled direct shape optimization~\cite{yuan2025shape}. Notably, Zhang \textit{et al.}~\cite{zhang2026fast} developed the general synthetic iterative scheme (GSIS) for the adjoint kinetic equation, reducing the time required for 3D shape optimization to a few hours.


Although adjoint methods have substantially reduced the cost of kinetic shape optimization, the formulations reviewed above assume single-species gases and fully diffuse reflection. In reality, atmospheric species composition varies with altitude~\cite{emmert2021msis}, i.e., the mole fraction of atomic O increases with altitude, which can replace $\mathrm{N_2}$ as the most abundant species. On the other hand, experimental studies of atomic O scattering on satellite materials show departures from fully diffuse reflection~\cite{xu2026inelastic}.
An efficient optimization method is therefore needed to account for these physical effects.

In this work, we develop a continuous adjoint method for 3D satellite shape optimization in multi-species rarefied flows. Coupled adjoint equations are derived for the multi-species kinetic model, together with adjoint wall boundary conditions for the Cercignani--Lampis (CL) reflection model~\cite{cercignani1971wall,chen2025cl}. We consider mixtures of $\mathrm{N_2}$, O, and $\mathrm{O_2}$ at 120 and 200~km. We use the $\varepsilon$-constraint method to obtain drag--volume Pareto fronts under common geometric constraints and different momentum accommodation coefficients. 

The remainder of this paper is organized as follows. Section~\ref{sec:model} describes the flow conditions and formulates the satellite shape optimization problem. The multi-species kinetic model, adjoint formulation, and boundary conditions are presented in Section~\ref{sec:method}. Section~\ref{sec:validation} describes the numerical implementation and validates the flow solutions and adjoint sensitivities. Section~\ref{sec:results} analyzes the optimized configurations and drag--volume tradeoffs under different atmospheric and wall conditions and evaluates the computational efficiency. Conclusions are drawn in Section~\ref{sec:conclusions}.


\section{Problem statement}\label{sec:model}

We consider drag reduction of a satellite body in non-reacting mixtures of $\mathrm{N_2}$, O, and $\mathrm{O_2}$ representative of atmospheric conditions at 120 and 200~km.
The corresponding free-stream conditions are constructed from annual and global averages of NRLMSIS~2.1 reference states~\cite{emmert2021msis,emmert2022msis}. The flow conditions and species compositions are summarized in Table~\ref{tab:flow_conditions}. The three species are the most abundant at both altitudes and together account for more than 99\% of the total number density. All species share the free-stream temperature and velocity; the latter is set to the circular-orbit velocity at each altitude. 
The two altitude cases capture the combined effects of density $\rho$, temperature $T_\infty$, velocity $U_\infty$, and mole fraction $X_s$ (with $s$ denoting the gas species).
The satellite surface is stationary and isothermal at $T_w=300$~K.

\begin{table}[!htb]
 \centering
 \caption{Free-stream conditions and species composition based on NRLMSIS~2.1 reference states~\cite{emmert2021msis,emmert2022msis}.}
 \label{tab:flow_conditions}
 \small
 \setlength{\tabcolsep}{5pt}
 \begin{tabular}{ccccccc}
  \toprule
  Altitude & \multirow{2}{*}{Species} & $\rho_{s,\infty}$ & \multirow{2}{*}{$X_s$} & $p_\infty$ & $T_\infty$ & $U_\infty$ \\
  (km) & & ($\mathrm{kg/m^3}$) & & (Pa) & (K) & ($\mathrm{m/s}$) \\
  \midrule
  \multirow{3}{*}{120} & $\mathrm{N_2}$ & $1.29\times10^{-8}$ & 0.72
  & \multirow{3}{*}{$1.99\times10^{-3}$} & \multirow{3}{*}{374.62} & \multirow{3}{*}{7,836.34} \\
  & O & $1.74\times10^{-9}$ & 0.17 & & & \\
  & $\mathrm{O_2}$ & $2.25\times10^{-9}$ & 0.11 & & & \\
  \midrule
  \multirow{3}{*}{200} & O & $9.83\times10^{-11}$ & 0.54
  & \multirow{3}{*}{$8.77\times10^{-5}$} & \multirow{3}{*}{927.18} & \multirow{3}{*}{7,788.49} \\
  & $\mathrm{N_2}$ & $1.37\times10^{-10}$ & 0.43 & & & \\
  & $\mathrm{O_2}$ & $1.09\times10^{-11}$ & 0.03 & & & \\
  \bottomrule
 \end{tabular}
\end{table}

\subsection{Satellite configuration}\label{subsec:configuration}

\begin{figure}[t]
 \centering
 \includegraphics[width=0.98\linewidth]{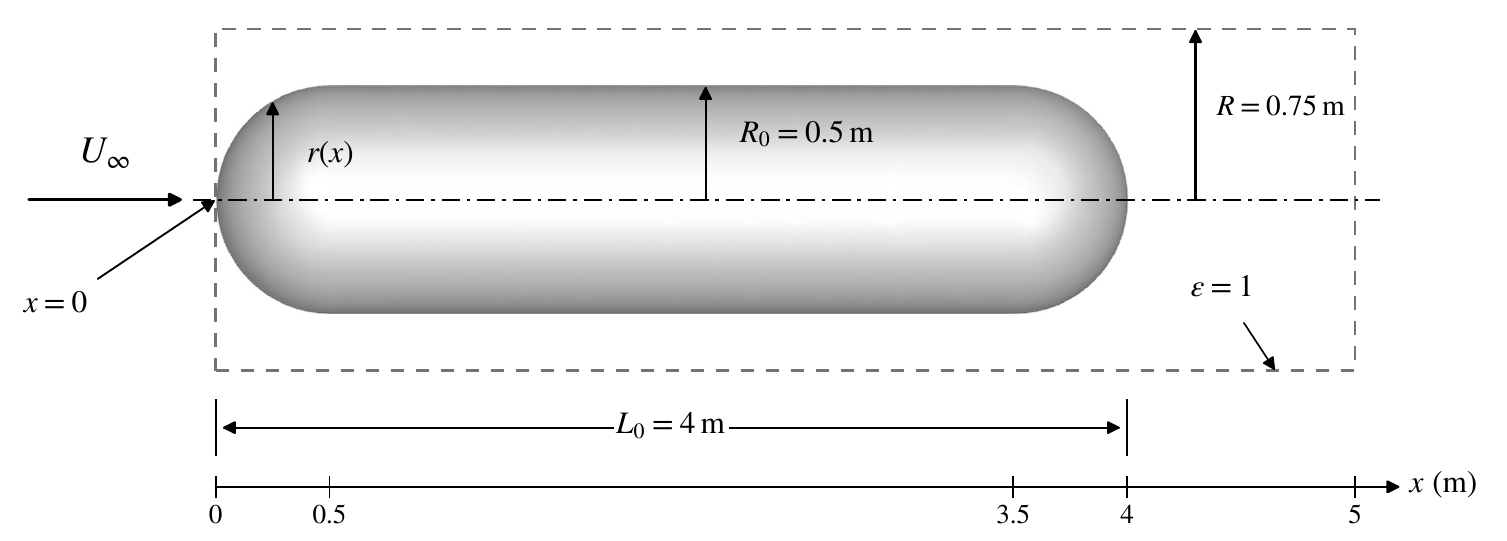}
 \caption{Initial satellite configuration and geometric definitions. The dashed outline denotes the maximum-volume cylindrical reference.}
 \label{fig:geometry_definition}
\end{figure}

The satellite body is represented as a solid of revolution aligned with the free stream.
All optimizations start from the same capsule-shaped body shown in Fig.~\ref{fig:geometry_definition}: a circular cylinder of radius $R_0=0.5$~m and length $3$~m capped by two hemispheres, giving a total length of $L_0=4$~m.

The meridional profile is parameterized using the class-shape transformation (CST) method~\cite{kulfan2008geometry}.
With $\zeta=x_0/L_0\in[0,1]$, where $x_0$ is the axial coordinate of the initial configuration, the current coordinates are
\begin{equation}
\begin{aligned}
 x(\zeta)&=L\zeta,\\
 r(\zeta)&=R_0\zeta^{N_1}(1-\zeta)^{N_2}\sum_{i=0}^{10}A_iB_i^{10}(\zeta),
\end{aligned}
\label{eq:cst_geometry}
\end{equation}
where $B_i^{10}(\zeta)=\binom{10}{i}\zeta^i(1-\zeta)^{10-i}$ are the tenth-order Bernstein basis functions. Revolving this profile about the $x$ axis defines the surface. The 14 design variables in Eq.~\eqref{eq:cst_geometry} are $\boldsymbol Q=(L,A_0,\ldots,A_{10},N_1,N_2)^{\mathsf T}$.
$L$ is the body length, $A_i$ control the radial profile, and $N_1$ and $N_2$ control its behavior near the two ends.
The body volume and maximum radius are
\begin{equation}
 V=\pi\int_0^Lr^2(x)\,\mathrm dx,
 \qquad R_{\max}=\max_{0\le x\le L}r(x).
\label{eq:volume_radius}
\end{equation}

\subsection{Optimization problem}\label{subsec:optimization_problem}

Let $\Gamma_w$ denote the satellite surface and $\bm n$ its unit normal directed from the gas into the solid. The wall-normal stress and tangential traction contributed by species $s$ are denoted by $p_{n,s}$ and $\bm\sigma_{w,s}$, respectively. These quantities are evaluated from the molecular momentum flux, as given in Eq.~\eqref{eq:wall_traction}. Their contributions to drag in the free-stream direction are termed pressure drag and skin-friction drag, respectively:
\begin{equation}
\begin{gathered}
 J_{p,s}=\int_{\Gamma_w}p_{n,s}(\bm n\cdot\bm e_x)\,\mathrm dS,
 \qquad
 J_{f,s}=\int_{\Gamma_w}\bm\sigma_{w,s}\cdot\bm e_x\,\mathrm dS,
\end{gathered}
\label{eq:drag_decomposition}
\end{equation}
where $\bm e_x$ is the unit vector in the free-stream direction, $\mathrm dS$ is the surface area element; $J=J_p+J_f$ is the total drag, where $J_p=\sum_sJ_{p,s}$ and $ J_f=\sum_sJ_{f,s}$.

Our goal is to minimize the drag while maximizing the satellite volume.
The $\varepsilon$-constraint method~\cite{mavrotas2009epsilon} converts the bi-objective problem into a series of drag-minimization problems with prescribed lower bounds on volume. Varying the volume bound traces out the drag--volume Pareto front. For a prescribed bound, the subproblem is formulated as
\begin{equation}
\begin{aligned}
 \underset{\boldsymbol Q}{\operatorname{minimize}}\quad &J(\boldsymbol Q),\\
 \operatorname{subject\ to}\quad \operatorname{Volume:~~} &V(\boldsymbol Q)\ge V_{\mathrm{req}}(\varepsilon),\\
 \operatorname{Length:~~} &3~\mathrm m\le L\le5~\mathrm m,\\
 \operatorname{Radius:~~}&0.45~\mathrm m\le R_{\max}\le0.75~\mathrm m,\\
 \operatorname{Slenderness\  ratio:~~} &\frac{L}{R_{\max}}\le10.
\end{aligned}
\label{eq:optimization_problem}
\end{equation}
The bounds on length, maximum radius, and slenderness ratio are chosen with GOCE~\cite{esa2008goce} and SLATS~\cite{jaxa2017slats} as size references.
The prescribed volume requirement is
\begin{equation}
 V_{\mathrm{req}}(\varepsilon)
 =(1-\varepsilon)V_{\mathrm{min}}+\varepsilon V_{\mathrm{max}},
\label{eq:volume_requirement}
\end{equation}
where $\varepsilon\in[0,1]$, $V_{\mathrm{min}}=1.034~\mathrm{m^3}$, and $V_{\mathrm{max}}=8.8357~\mathrm{m^3}$. The common lower volume requirement is selected from the designs obtained without a volume constraint, as discussed in Sec.~\ref{subsec:drag_reduction}.
The upper reference volume $V_{\mathrm{max}}$ corresponds to a cylinder with the maximum permitted length ($L=5$~m) and radius ($R=0.75$~m).

\section{Adjoint-based optimization methodology}\label{sec:method}

Our previous studies~\cite{zhang2026fast,yuan2026vleo} considered single-species BGK flows with diffuse reflection. Atmospheric flows around VLEO satellites, however, involve multiple species whose number densities vary with altitude, while gas scattering from satellite materials can deviate from fully diffuse reflection. Thus, in this section, we develop a continuous adjoint method for satellite shape optimization in atmospheric flows. The method comprises coupled multi-species adjoint equations and adjoint wall boundary conditions for the equivalent CL reflection model. It enables us to investigate how atmospheric composition and gas--surface interactions affect the optimized satellite configurations and their drag.

\subsection{Flow and adjoint equations}\label{subsec:kinetic_model}

For satellite flows in the free-molecular and transition regimes, Kozak and Sharipov~\cite{kozak2012aerothermodynamics} reported close agreement in drag predictions between monatomic and diatomic gas models.  Therefore, the mixture flow is described using the multi-species kinetic model~\cite{li2024kinetic}, retaining only the translational degrees of freedom of each species.

Let $f_s(\bm x,\bm\xi)$ denote the mass distribution function of species $s$, where $\bm x$ and $\bm\xi$ are the position and molecular velocity, respectively. The species density $\rho_s$, velocity $\bm u_s$, temperature $T_s$, pressure tensor $\bm\Pi_s$, and heat flux $\bm q_s$ are defined by the following velocity moments:
\begin{equation}
 \left(\rho_s,\,\rho_s\bm u_s,\,n_sk_BT_s,\,\bm\Pi_s,\,\bm q_s\right)=\int_{\mathbb R^3}\left(1,\,\bm\xi,\,\frac{|\bm c_s|^2}{3},\,\bm c_s\bm c_s,\,\frac{|\bm c_s|^2}{2}\bm c_s\right)f_s\,\mathrm d\bm\xi,
\label{eq:species_moments}
\end{equation}
where $\bm c_s=\bm\xi-\bm u_s$ is peculiar velocity, $k_B$ is the Boltzmann constant, and $n_s=\rho_s/m_s$ is the number density of species $s$, with $m_s$ being the molecular mass of species $s$.
At the wall, the surface traction $\bm t_s$, wall-normal stress $p_{n,s}$, and tangential traction $\bm\sigma_{w,s}$ are calculated from the molecular momentum flux as follows:
\begin{equation}
 \bm t_s=\int_{\mathbb R^3}\xi_n\bm\xi f_s\,\mathrm d\bm\xi,
 \qquad
 p_{n,s}=\bm t_s\cdot\bm n,
 \qquad
 \bm\sigma_{w,s}=\bm t_s-p_{n,s}\bm n,
\label{eq:wall_traction}
\end{equation}
where $\xi_n=\bm\xi\cdot\bm n$.

The steady governing equation is
\begin{equation}
 \bm{\xi}\cdot\nabla_{\bm x} f_s
 =\mathcal C_s(\bm f)
 =\sum_{r=1}^{N_{\mathrm{sp}}}\frac{g_{sr}-f_s}{\tau_{sr}},
 \qquad s=1,\cdots,N_{\mathrm{sp}}.
\label{eq:mixture_kinetic}
\end{equation}
Here $N_{\mathrm{sp}}$ is the number of species, $\bm f=(f_1,\cdots,f_{N_{\mathrm{sp}}})$, and $g_{sr}$ and $\tau_{sr}$ are the target distribution and relaxation time for collisions between species $s$ and $r$. The target distributions, collision parameters, and species properties are given in \ref{app:mixture_model}.

To derive the multi-species adjoint equations, we introduce the species adjoint distributions $\bm\phi=(\phi_1,\cdots,\phi_{N_{\mathrm{sp}}})$ and boundary multipliers $\lambda_s$. The Lagrangian is
\begin{equation}
\begin{aligned}
 \mathcal L={}&J+\sum_s\int_{\Omega}\int_{\mathbb R^3}
 \phi_s\bigl[\bm\xi\cdot\nabla_{\bm x}f_s-\mathcal C_s(\bm f)\bigr]
 \,\mathrm d\bm\xi\,\mathrm d\bm x
 +\sum_s\int_{\partial\Omega}\int_{\xi_n<0}
 \lambda_s\bigl(f_s-f_{b,s}\bigr)
 \,\mathrm d\bm\xi\,\mathrm dS,
\end{aligned}
\label{eq:adjoint_lagrangian}
\end{equation}
where $\Omega$ is the gas domain and $\partial\Omega$ comprises the satellite surface and the far-field boundary. Here $\xi_n$ is the molecular velocity along the outward normal of the gas domain. The boundary condition determines the incoming distribution $f_{b,s}$ for $\xi_n<0$. When the flow equations and boundary conditions are satisfied, $\mathcal L=J$. The adjoint variables $\phi_s$ and $\lambda_s$ are chosen to make the first variation of $\mathcal L$ with respect to $\bm f$ vanish, i.e., $\delta_{\bm f}\mathcal L=0$, allowing the drag gradient to be evaluated from the explicit geometric dependence of $\mathcal L$ without computing the flow variations. Integrating the transport terms by parts and enforcing this condition yields the coupled adjoint equations:
\begin{equation}
 -\bm\xi\cdot\nabla\phi_s
 =-\sum_{r=1}^{N_{\mathrm{sp}}}\frac{\phi_s}{\tau_{sr}}
 +\bm K_s^{\mathsf T}
 \sum_{i=1}^{N_{\mathrm{sp}}}\sum_{j=1}^{N_{\mathrm{sp}}}
 \int_{\mathbb R^3}\phi_i
 \left[
  \frac{1}{\tau_{ij}}\frac{\partial g_{ij}}{\partial\bm W_s}
  -\frac{g_{ij}-f_i}{\tau_{ij}^{\,2}}
   \frac{\partial\tau_{ij}}{\partial\bm W_s}
 \right]\,\mathrm d\bm\xi,
\label{eq:mixture_adjoint}
\end{equation}
where $\bm W_s$ collects the macroscopic variables of species $s$, $\bm K_s$ contains the corresponding moment weights, and $\mathsf T$ stands for the transpose. Their definitions and the derivation are given in \ref{app:adjoint_details}. Since $g_{ij}$ and $\tau_{ij}$ depend only on the states of species $i$ and $j$, their derivatives with respect to $\bm W_s$ vanish for $s\notin\{i,j\}$. 

It should be noted that, as the adjoint variable $\lambda_s$ multiplies only the boundary constraint, it enters the adjoint problem solely through the boundary conditions and not the adjoint equation in the gas domain. At the wall, for instance, the adjoint boundary conditions involve both $\lambda_s$ and $\phi_s$, see Eqs.~\eqref{eq:wall_boundary_multiplier} and \eqref{eq:adjoint_matching_wall}.

\subsection{Kinetic and adjoint boundary conditions}



Experimental studies of the atomic O scattering on satellite materials reveal non-diffuse reflection~\cite{xu2026inelastic}. Thus, we consider the CL boundary condition~\cite{cercignani1971wall} with tangential-momentum accommodation coefficients $\alpha_t=1.0$, $0.9$, and $0.8$, while the normal-energy accommodation coefficient is fixed at $\alpha_n=1.0$. The case $\alpha_t=1.0$ corresponds to diffuse reflection. 

The CL boundary condition is implemented using an equivalent formulation~\cite{chen2025cl}. The reflected distribution $f_{b,s}$ is constructed as an anisotropic Gaussian that satisfies mass conservation and the CL relations for tangential momentum and energy exchange. See details in \ref{app:matching_boundary}. The equivalent formulation is validated by comparing the predicted surface stresses and drag with DSMC results obtained using the CL scattering model in Section~\ref{sec:validation}.

The corresponding adjoint wall boundary conditions are obtained by requiring the sum of the boundary terms arising from the drag objective, the kinetic transport term, and the wall boundary constraint to vanish in $\delta_{\bm f}\mathcal L$. Their explicit expressions are given in \ref{app:adjoint_wall_boundary}.

At the far-field boundary, $f_{b,s}=\mathcal M_s(\bm W_{s,\infty})$ is prescribed for $\xi_n<0$, where $\mathcal M_s$ is the species Maxwellian and $\bm W_{s,\infty}$ denotes the free-stream macroscopic state specified by the conditions in Table~\ref{tab:flow_conditions}. Since the drag objective has no far-field contribution, setting the coefficient of the arbitrary variation $\delta f_s^+$ in $\delta_{\bm f}\mathcal L$ to zero yields $\phi_s^+=0$ for $\xi_n>0$.



\section{Numerical validations}\label{sec:validation}

In this section, we briefly describe the numerical methods and validate the flow solver and equivalent CL boundary condition against DSMC results. The adjoint design sensitivities are then compared with central finite-difference estimates to verify the accuracy of the adjoint solver. 

\subsection{Kinetic solvers}\label{subsec:implementation}

The kinetic and adjoint equations are solved using the general synthetic iterative scheme (GSIS)~\cite{zhang2026fast,zhang2024efficient,zeng2024general}. Finite-volume discretization is used in physical space on 3D meshes, while velocity integrals are evaluated on species-specific unstructured grids (Fig.~\ref{fig:velocity_grids_n2}). At each resolution, the same velocity grid is used for each species across the altitude cases and wall conditions.


Velocity-space integration errors can cause discrepancies between the analytical and discrete moments of the Maxwellian, leading to a loss of discrete conservation~\cite{mieussens2000}. We therefore apply velocity-space integral-error compensation~\cite{yuan2020conservative} to the macroscopic moment update:
\begin{equation}
 \bm W_s^{n+1}=[f_s^{n+1}]+\langle\mathcal M_s(\bm W_s^n)\rangle-[\mathcal M_s(\bm W_s^n)],
\label{eq:flow_moment_compensation}
\end{equation}
where $n$ is the iteration index. The operators $\langle\cdot\rangle$ and $[\cdot]$ denote analytical and numerical evaluation of the corresponding velocity moments, respectively. For the conserved moments, Eq.~\eqref{eq:flow_moment_compensation} gives $[f_s]-[\mathcal M_s(\bm W_s)]=\bm 0$ at convergence. The same compensation principle is also applied to the macroscopic moments in the adjoint solver.

At each optimization step, the converged flow and adjoint solutions provide the drag and its shape sensitivities. The design gradient is obtained by mapping the shape sensitivities to the CST design variables, see details in Ref.~\cite{zhang2026fast}. The design variables are updated using the method of moving asymptotes~\cite{svanberg1987mma,svanberg2002ccsa}, together with the prescribed constraints and their gradients. The surface mesh follows the updated CST geometry, while the interior mesh is deformed using the spring method.

\subsection{Validation of primal kinetic solver and the boundary condition} \label{subsec:validation}

\begin{figure}[!t]
 \centering
 \subfigure[Standard mesh: 132,754 cells]{%
  \includegraphics[width=0.45\linewidth]{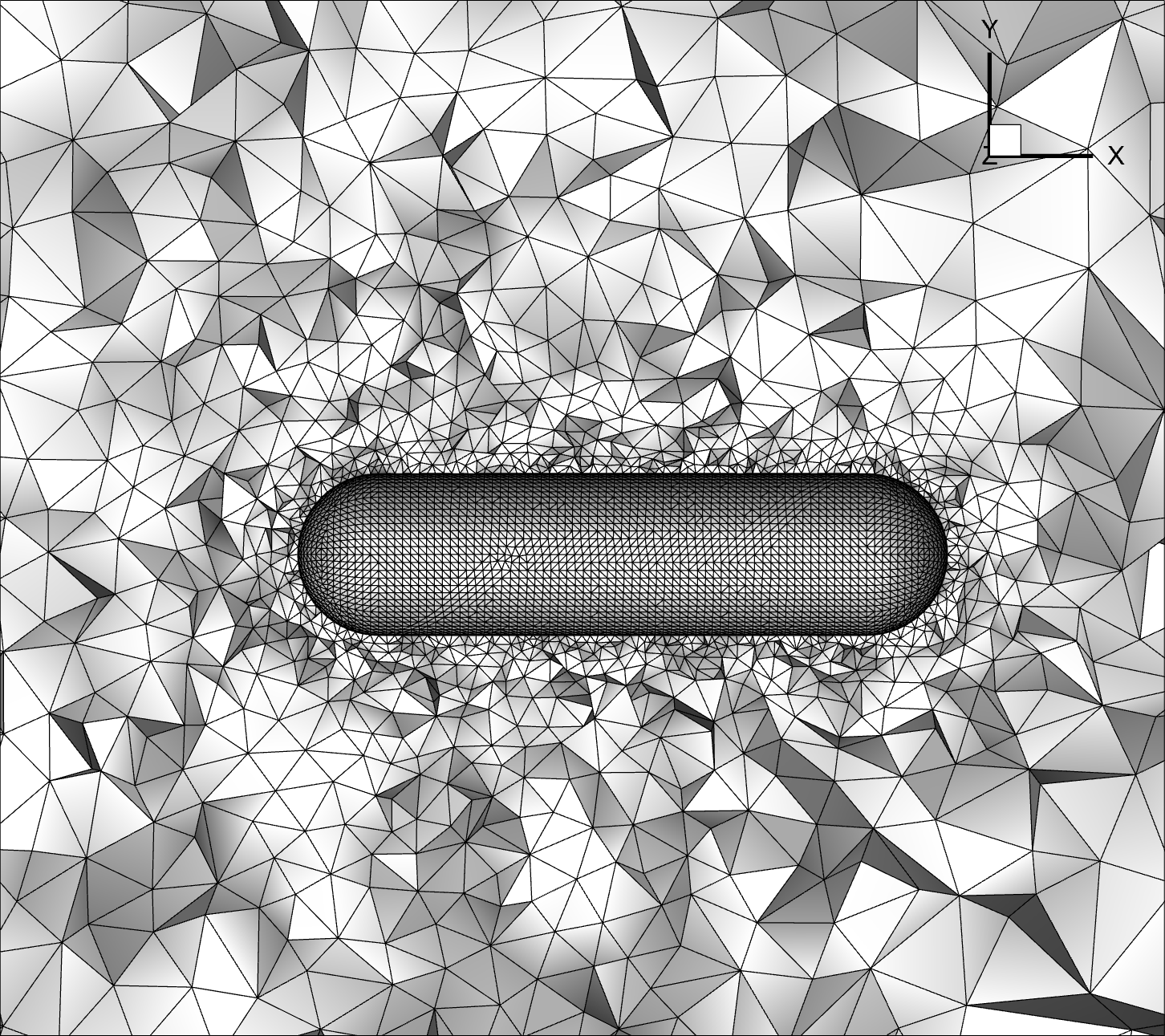}%
  \label{fig:physical_grid_standard}}
  \hspace{5mm}
 \subfigure[Refined mesh: 709,067 cells]{%
  \includegraphics[width=0.45\linewidth]{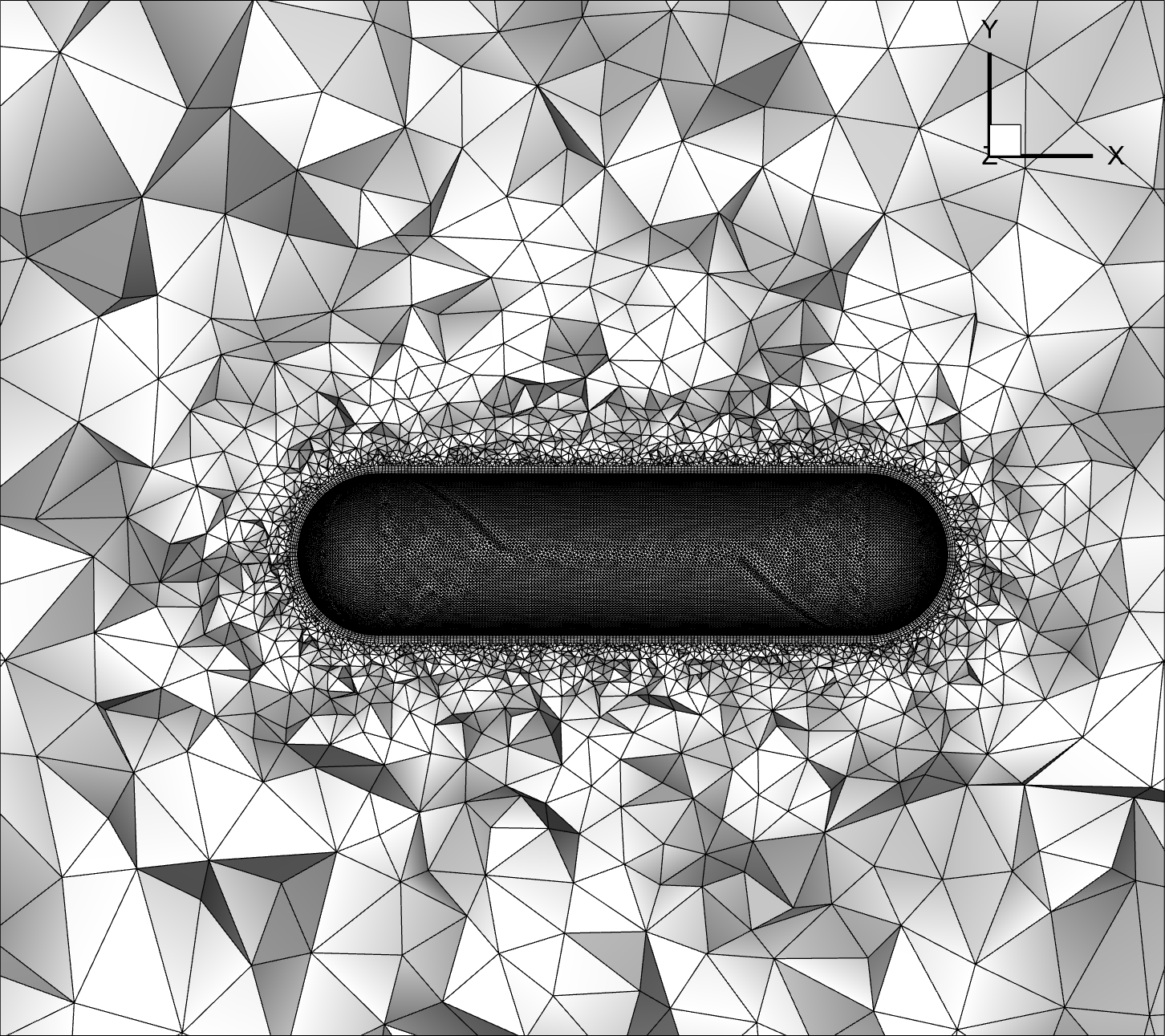}%
  \label{fig:physical_grid_refined}}
 \caption{Standard and refined physical-space meshes around the initial capsule configuration.}
 \label{fig:physical_grids}
\end{figure}

\begin{figure}[!htbp]
 \centering
 \subfigure[Standard grid: 9,735 discrete velocities]{%
  \includegraphics[width=0.49\linewidth]{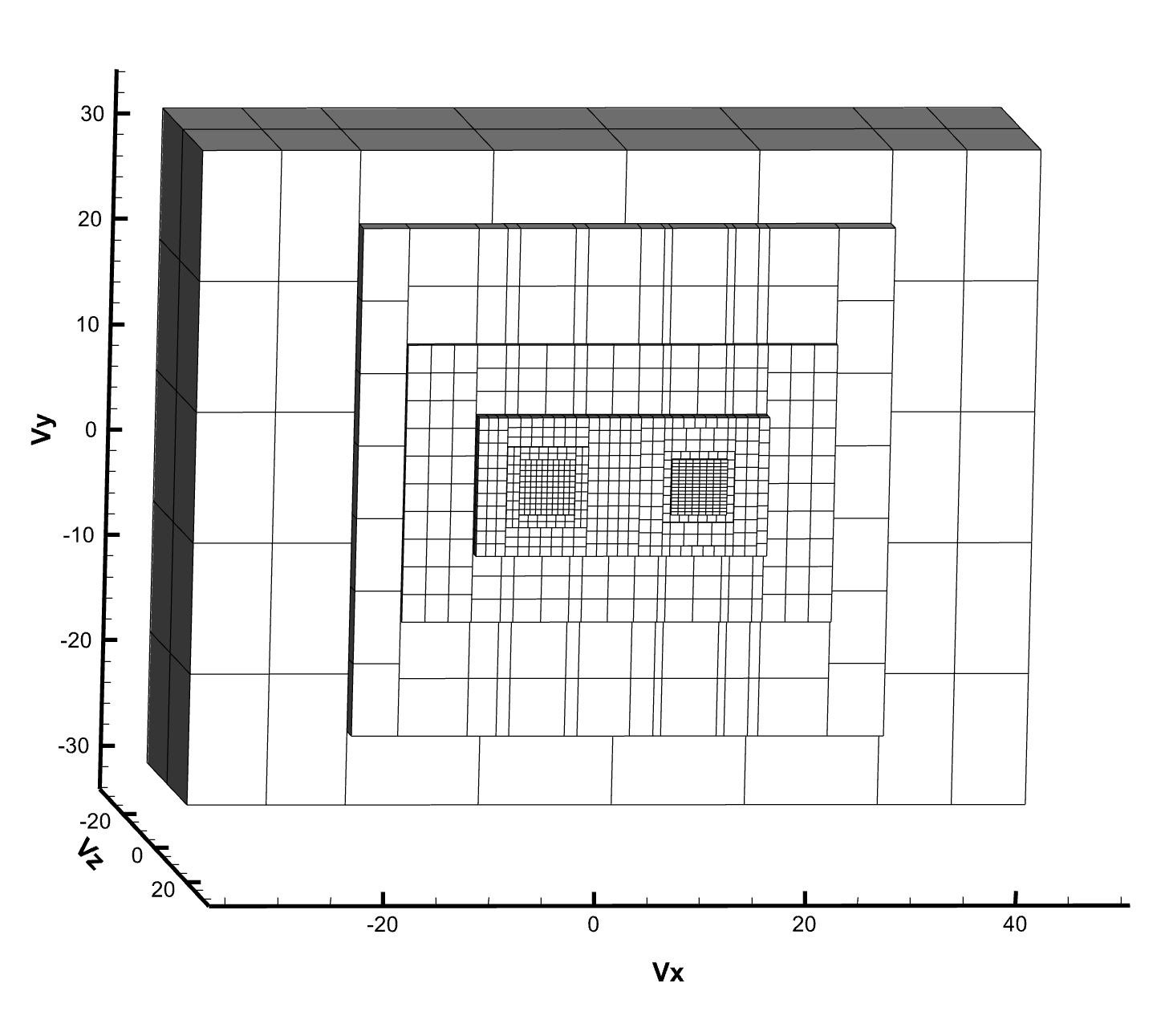}%
  \label{fig:velocity_grid_n2_standard}}
 \hfill
 \subfigure[Refined grid: 57,640 discrete velocities]{%
  \includegraphics[width=0.49\linewidth]{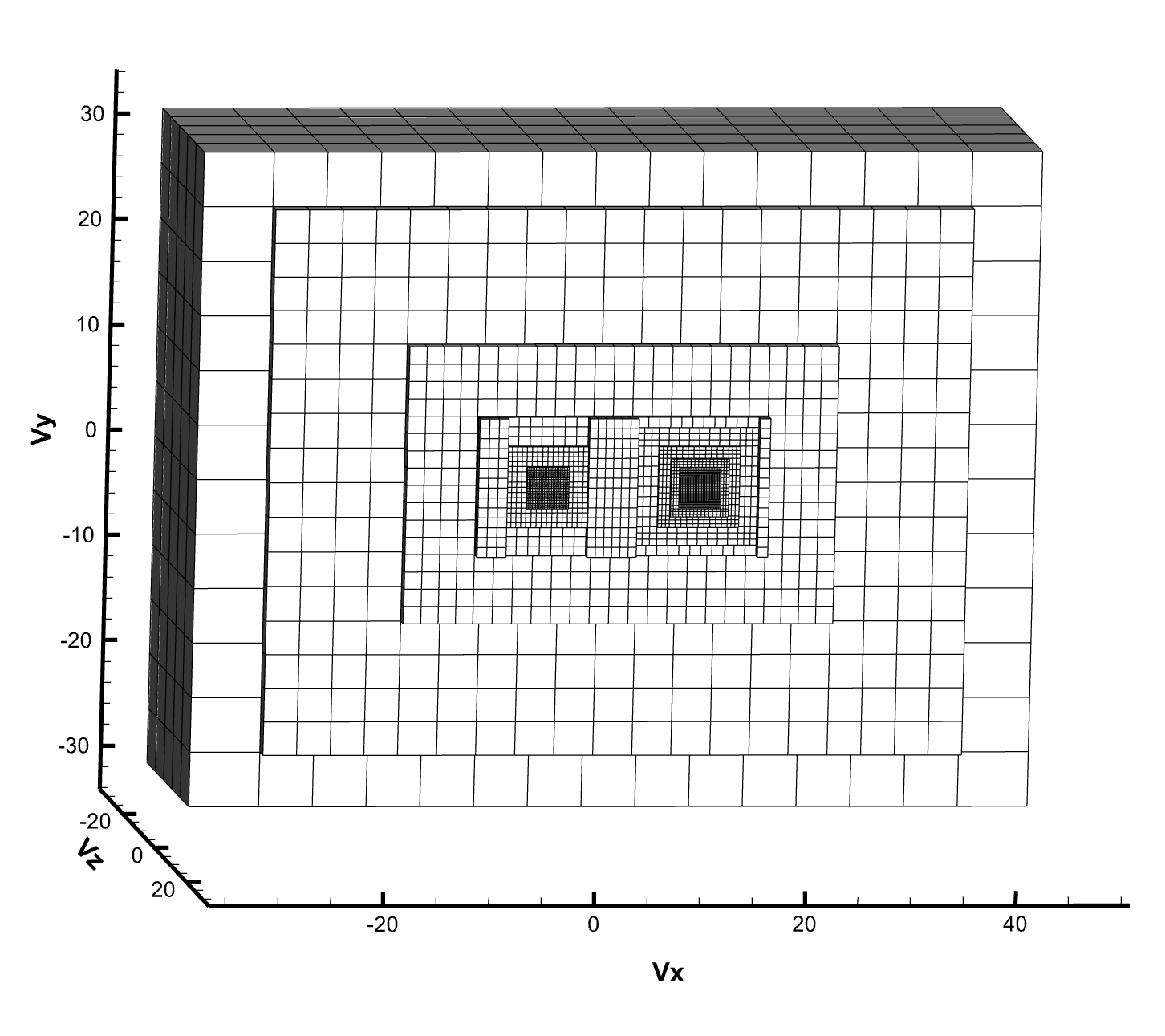}%
  \label{fig:velocity_grid_n2_refined}}
 \caption{Schematics of the standard and refined velocity-space grids for $\mathrm{N_2}$, with local refinement near zero molecular velocity and the free-stream velocity~\cite{zhang2024efficient}. The velocity coordinates are normalized by the thermal speed $\sqrt{R_{\mathrm{N_2}}T_0}$, where $R_{\mathrm{N_2}}$ is the specific gas constant of $\mathrm{N_2}$ and $T_0=1000$~K.
 The grids for O and \(\mathrm{O_2}\) use the same local refinement strategy and are not shown here. The standard and refined grids contain 8,904 and 56,964 discrete velocities for O, and 9,825 and 58,176 for \(\mathrm{O_2}\).
 }
 \label{fig:velocity_grids_n2}
\end{figure}

The flow solutions on the initial capsule configuration shown in Fig.~\ref{fig:geometry_definition} are validated against the DSMC code SPARTA~\cite{plimpton2019direct} with the CL boundary condition at 120 and 200~km for $\alpha_t=1.0$, $0.9$, and $0.8$. At 120~km, the physical and velocity grids are refined simultaneously to assess the effect of grid resolution on the surface loads and drag. Figures~\ref{fig:physical_grids} and~\ref{fig:velocity_grids_n2} show the standard and refined grids in physical and velocity space, respectively. 

\begin{figure}[!htbp]
 \centering
 \subfigure[Normal stress]{
  \includegraphics[width=0.49\linewidth]{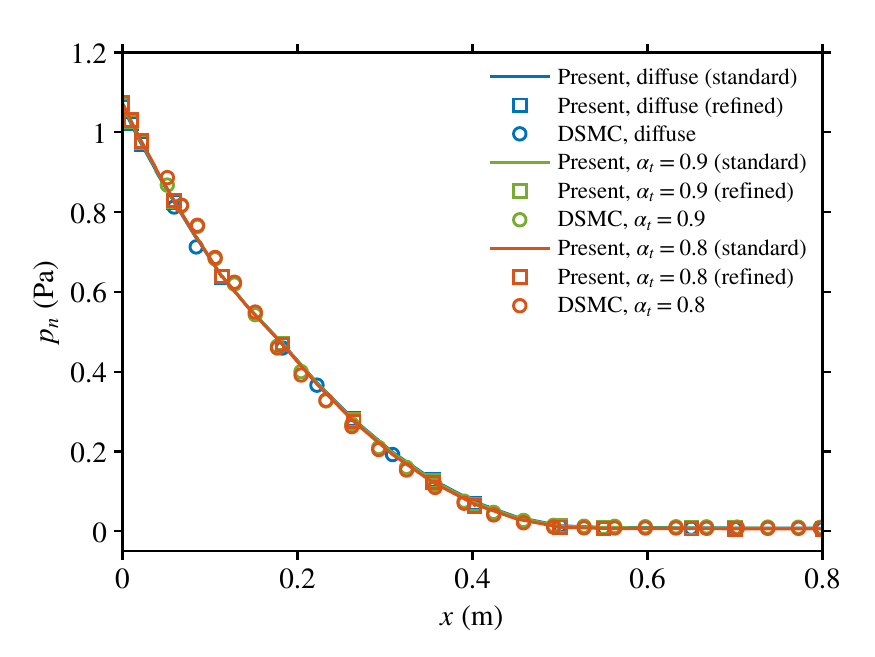}%
  \label{fig:validation_120km_pn}}
 \hfill
 \subfigure[Axial shear stress]{%
  \includegraphics[width=0.49\linewidth]{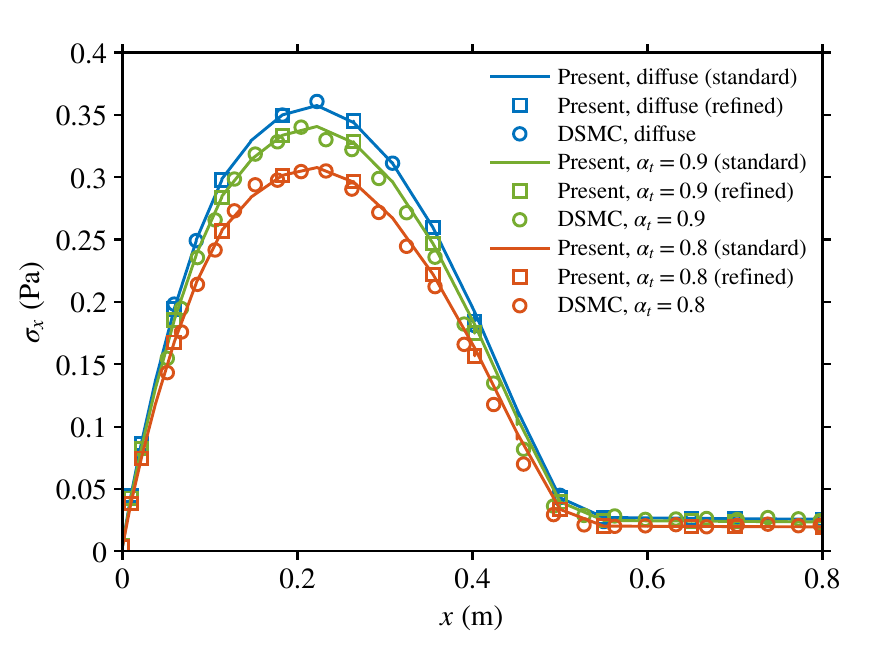}%
  \label{fig:validation_120km_tau}}
 \caption{Surface-load comparison with DSMC on the initial configuration at 120~km for diffuse reflection, $\alpha_t=0.9$, and $\alpha_t=0.8$.}
 \label{fig:validation_120km}
 \par\medskip
 \begin{minipage}{\linewidth}
 \captionsetup{type=table}
 \centering
 \caption{Comparison of species drag $J_s$ and total drag $J$ (mN) with DSMC on the initial configuration. Present results use the standard grids unless marked as refined.}
 \label{tab:drag_validation}
 \small
 \setlength{\tabcolsep}{6pt}
 \renewcommand{\arraystretch}{1.15}
 \begin{tabular*}{\linewidth}{@{\extracolsep{\fill}}ccccccc@{}}
  \toprule
  Altitude & \multirow{2}{*}{$\alpha_t$} & \multirow{2}{*}{Method} & \multirow{2}{*}{$J_{\mathrm{N_2}}$} & \multirow{2}{*}{$J_{\mathrm O}$} & \multirow{2}{*}{$J_{\mathrm{O_2}}$} & \multirow{2}{*}{$J$} \\
  (km) & & & & & & \\
  \midrule
  \multirow{9}{*}{120} & \multirow{3}{*}{1.0} & Present & 771.5 & 110.2 & 133.4 & 1{,}015.1 \\
      & & Present (refined) & 770.9 & 110.5 & 134.6 & 1{,}016.0 \\
      & & DSMC & 764.1 & 111.7 & 136.5 & 1{,}012.3 \\
      & \multirow{3}{*}{0.9} & Present & 757.1 & 108.6 & 130.2 & 995.9 \\
      & & Present (refined) & 754.6 & 108.1 & 130.3 & 993.0 \\
      & & DSMC & 751.2 & 106.5 & 130.0 & 987.7 \\
      & \multirow{3}{*}{0.8} & Present & 707.4 & 101.1 & 121.2 & 929.7 \\
      & & Present (refined) & 707.0 & 100.8 & 121.3 & 929.1 \\
      & & DSMC & 706.7 & 100.0 & 121.7 & 928.4 \\
  \midrule
  \multirow{6}{*}{200} & \multirow{2}{*}{1.0} & Present & 8.87 & 6.92 & 0.694 & 16.48 \\
      & & DSMC & 8.97 & 6.91 & 0.699 & 16.57 \\
      & \multirow{2}{*}{0.9} & Present & 8.33 & 6.49 & 0.652 & 15.47 \\
      & & DSMC & 8.48 & 6.46 & 0.647 & 15.58 \\
      & \multirow{2}{*}{0.8} & Present & 7.79 & 6.05 & 0.610 & 14.45 \\
      & & DSMC & 7.87 & 6.10 & 0.615 & 14.58 \\
  \bottomrule
 \end{tabular*}
 \end{minipage}
\end{figure}

Figure~\ref{fig:validation_120km} compares the mixture normal stress $p_n=\sum_s p_{n,s}$ and axial shear stress $\sigma_x=\sum_s\bm\sigma_{w,s}\cdot\bm e_x$ at 120~km. The standard and refined grids yield nearly identical distributions, and both agree with DSMC for all three wall conditions. Reducing $\alpha_t$ lowers the forebody shear stress while the normal stress remains nearly unchanged.

Table~\ref{tab:drag_validation} compares the species and total drag predicted by the present method with the DSMC results at both altitudes. The results agree well, with total-drag errors below 1\% and a maximum species-drag error of approximately 2.3\%. The agreement with DSMC confirms the accuracy of the surface stresses and drag predicted using the simplified kinetic model and boundary condition.

\subsection{Validation of adjoint kinetic solver}

\begin{figure}[t]
 \centering
 \includegraphics[width=0.75\linewidth]{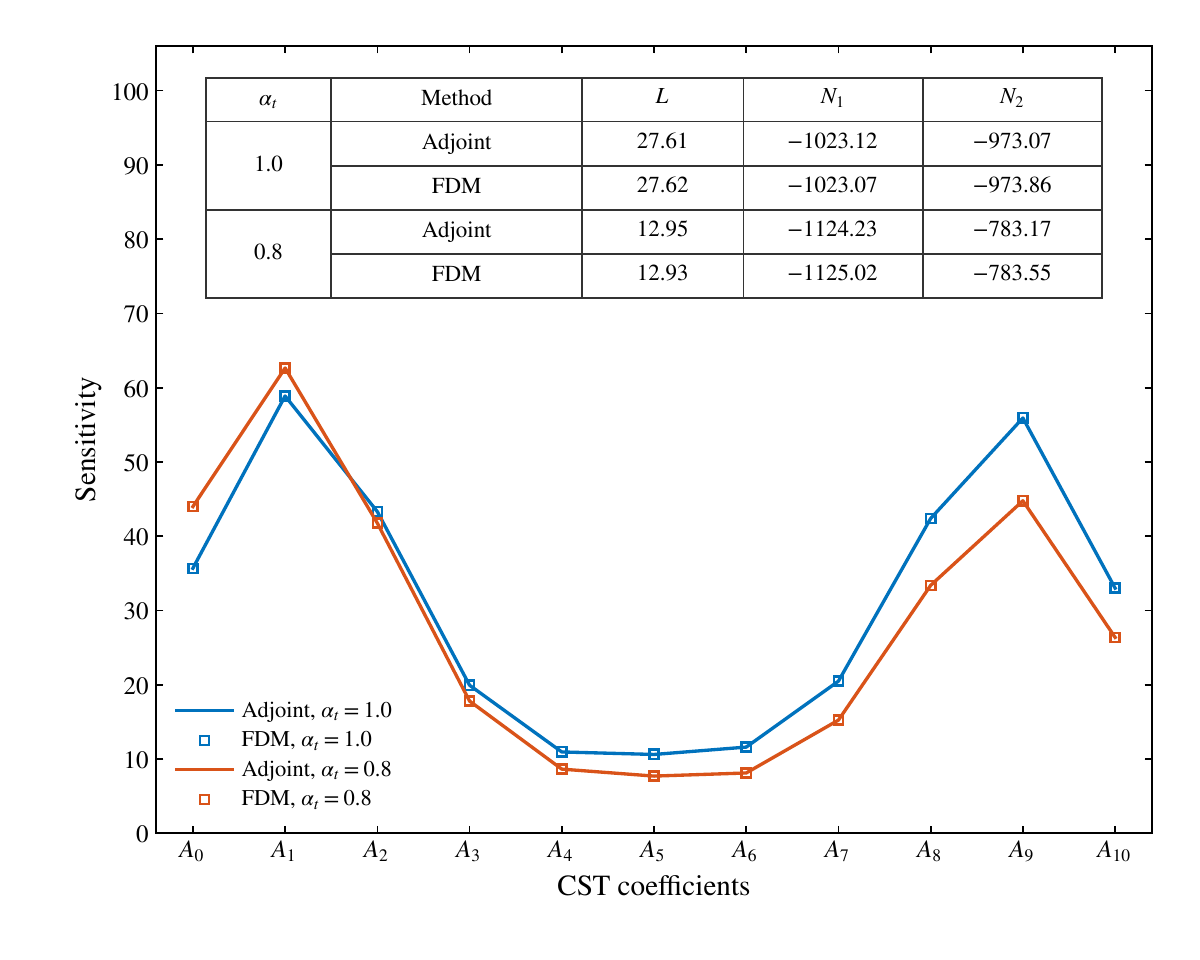}
 \caption{Comparison of adjoint and central-difference drag sensitivities at 120~km for $\alpha_t=1.0$ and $0.8$. Lines and symbols show adjoint and finite-difference results, respectively; sensitivities to $L$, $N_1$, and $N_2$ are listed in the inset table.} 
 \label{fig:gradient_validation_120km}
\end{figure}

The adjoint design sensitivities are then validated against central finite differences. The comparison covers all 14 design variables in Eq.~\eqref{eq:cst_geometry} at 120~km for $\alpha_t=1.0$ and $0.8$, using the normalized drag $\widetilde J=J/(1.99\times10^{-3}~\mathrm N)$. For the $i$th design variable $Q_i$, $g_i=\partial\widetilde J/\partial Q_i$ denotes the design sensitivity; its central finite-difference approximation is
\begin{equation}
 g_i^{\mathrm{FD}}
 =\frac{\widetilde J(\boldsymbol Q+h\bm e_i)-\widetilde J(\boldsymbol Q-h\bm e_i)}{2h},
\label{eq:validation_finite_difference}
\end{equation}
where $h = 0.005$ and $\bm e_i$ is the unit vector in the $i$th design direction. Figure~\ref{fig:gradient_validation_120km} shows close agreement between the adjoint and central-difference sensitivities. The adjoint results reproduce both the signs and magnitudes of the sensitivities to the body length, radial shape coefficients, and end-shape exponents. The relative error between the adjoint and finite-difference sensitivity is below 0.2\% for all 14 design variables under both wall conditions. These results confirm the accuracy of the design gradients used in the subsequent shape optimizations.


\section{Optimization results}\label{sec:results}

We examine how volume requirements, wall accommodation, and atmospheric conditions affect the optimized satellite configurations and drag--volume tradeoffs at 120 and 200~km. These effects are interpreted through the pressure and skin-friction drag components and the contributions of individual species. The optimization histories and computational cost are also presented to assess the efficiency of obtaining individual Pareto solutions.

\subsection{Optimization without a volume constraint}\label{subsec:drag_reduction}

We compare the drag--volume tradeoffs under different atmospheric and wall conditions at a common volume requirement, and we therefore first determine the lower volume bound $V_{\mathrm{min}}$ in Eq.~\eqref{eq:volume_requirement}. The volumes of the minimum-drag configurations under the geometric constraints provide the basis for this choice, as each such configuration already satisfies any requirement below its own volume, so imposing it would not change the minimum drag.

\begin{table}[!thbp]
 \centering
 \caption{Geometric parameters of configurations optimized in gas mixtures without a volume constraint at 120 and 200~km.}
 \label{tab:novol_mixture_designs}
 \small
 \setlength{\tabcolsep}{10pt}
 \renewcommand{\arraystretch}{1.15}
 \begin{tabular}{ccccc}
  \toprule
  \multirow{2}{*}{$\alpha_t$} & \multicolumn{2}{c}{120~km} & \multicolumn{2}{c}{200~km} \\
  \cmidrule(lr){2-3}\cmidrule(lr){4-5}
   & $L$ (m) & $V$ ($\mathrm{m^3}$) & $L$ (m) & $V$ ($\mathrm{m^3}$) \\
  \midrule
  1.0 & 3.000 & 0.967 & 3.000 & 0.782 \\
  0.9 & 3.000 & 0.892 & 3.242 & 0.945 \\
  0.8 & 3.344 & 1.034 & 3.307 & 0.886 \\
  \bottomrule
 \end{tabular}
\end{table}

Accordingly, we minimize the drag at 120 and 200~km for $\alpha_t=1.0$, $0.9$, and $0.8$ without a volume constraint, subject only to the bounds on length, maximum radius, and slenderness ratio. Table~\ref{tab:novol_mixture_designs} summarizes the resulting lengths and volumes. Among these six configurations, the one at 120~km with $\alpha_t=0.8$ has the largest volume, $1.034~\mathrm{m^3}$, which we adopt as the common $V_{\mathrm{min}}$. The subsequent volume-constrained optimizations therefore start from a requirement no smaller than any of the six minimum-drag volumes.

\begin{figure}[!htbp]
 \centering
 \subfigure[Optimized meridional profiles at 120~km]{%
  \includegraphics[width=0.98\linewidth]{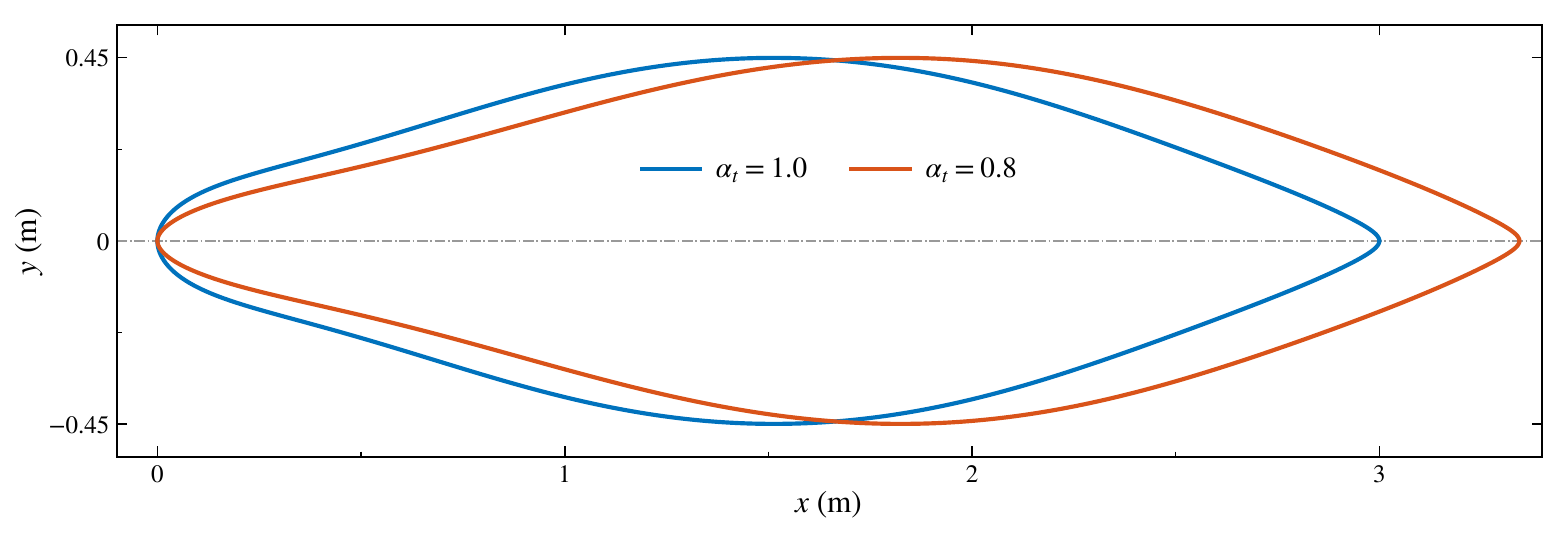}%
  \label{fig:novol_mixture_comparison_a}}
 \par\medskip
 \subfigure[Axial normal-stress component $p_x$ at 120~km]{%
  \includegraphics[width=0.48\linewidth]{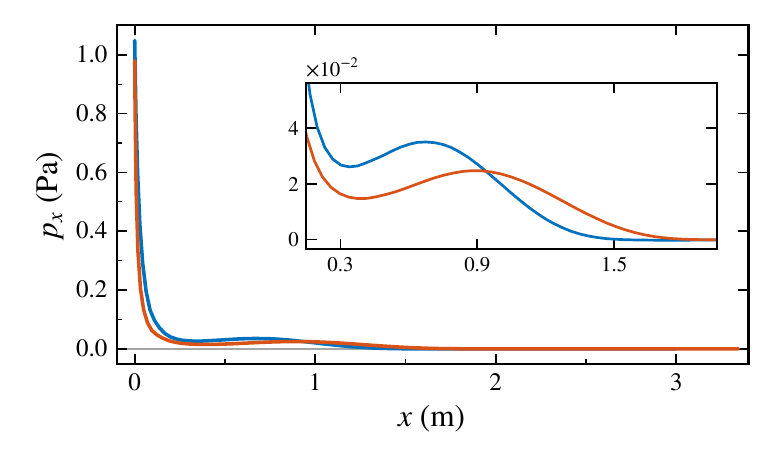}%
  \label{fig:novol_mixture_comparison_b}}
 \hfill
 \subfigure[Axial shear stress $\sigma_x$ at 120~km]{%
  \includegraphics[width=0.48\linewidth]{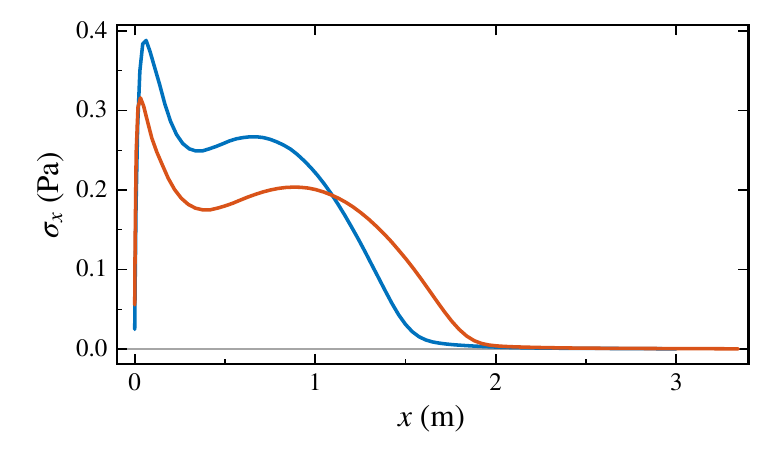}%
  \label{fig:novol_mixture_comparison_c}}
 \caption{Optimized mixture designs and surface loads without a volume constraint, with $\alpha_t=1.0$ or $0.8$. Profiles retain their true aspect ratio. Surface loads are evaluated under each design's wall condition and nodally interpolated along the upper meridian ($z=0$, $y\geq0$). The inset enlarges $0.15\leq x\leq1.95$~m.}
 \label{fig:novol_mixture_comparison}
\end{figure}

With the common lower volume bound established, we examine the 120~km results to understand how wall accommodation affects the minimum-drag configurations. Figure~\ref{fig:novol_mixture_comparison_a} shows that the configuration optimized at $\alpha_t=0.8$ is longer and has a narrower forebody than that obtained under diffuse reflection, with its maximum-radius location shifted downstream.

These geometric differences are consistent with the initial sensitivities in Fig.~\ref{fig:gradient_validation_120km}. All CST coefficient sensitivities are positive. Compared with fully diffuse reflection, the values at $\alpha_t=0.8$ are higher for $A_0$ and $A_1$ but lower for $A_2$--$A_{10}$, indicating a greater drag cost of increasing the radius near the nose and a smaller cost farther downstream. For the initial profile symmetric about $x=L_0/2$, the paired changes $\delta A_1=-\delta$ and $\delta A_9=\delta$, with $\delta>0$, give a smaller forebody radius and a larger afterbody radius. With $r(L_0-x)=r(x)$ and $\delta r(L_0-x)=-\delta r(x)$, the first-order volume and drag variations at fixed length are
\begin{equation}
\begin{aligned}
 \delta V
 &=2\pi\int_0^{L_0}r(x)\,\delta r(x)\,\mathrm dx=0,
 \qquad \delta\widetilde J
 =\left(
 \frac{\partial\widetilde J}{\partial A_9}
 -\frac{\partial\widetilde J}{\partial A_1}
 \right)\delta.
\end{aligned}
\label{eq:aft_volume_redistribution}
\end{equation}
For this aft redistribution of volume, the normalized drag changes by approximately $-2.96\delta$ and $-17.88\delta$ for $\alpha_t=1.0$ and $0.8$, respectively. The same paired perturbation therefore produces about six times greater drag reduction at $\alpha_t=0.8$. The sensitivity to $L$ also falls from 27.61 to $12.95~\mathrm{m}^{-1}$, indicating that lower tangential accommodation favors both axial extension and aft volume redistribution.

Figures~\ref{fig:novol_mixture_comparison_b} and~\ref{fig:novol_mixture_comparison_c} compare the surface-stress distributions of the two optimized configurations under their respective wall conditions. With $p_x=p_nn_x$ and $n_x=\bm n\cdot\bm e_x$, the $\alpha_t=0.8$ configuration has lower $p_x$ over the upstream forebody. Its axial shear stress is also lower near the nose but higher farther downstream, accompanying the downstream shift of the maximum-radius location.

\begin{table}[!th]
 \centering
 \caption{Cross-evaluation of the two 120~km mixture configurations. Rows specify the wall condition used for evaluation, and the two $J$ columns identify the wall conditions used to optimize the shapes. Changes are evaluated as the $\alpha_t=0.8$ shape minus the $\alpha_t=1.0$ shape at the same wall condition.}
 \label{tab:novol_120km_wall_swap}
 \small
 \setlength{\tabcolsep}{6pt}
 \renewcommand{\arraystretch}{1.15}
 \begin{tabular*}{\linewidth}{@{\extracolsep{\fill}}cccccc@{}}
  \toprule
  \multirow{2}{*}{$\alpha_t$} & \multicolumn{2}{c}{Total drag $J$ (mN)} & \multicolumn{3}{c}{Drag change (mN)} \\
  \cmidrule(lr){2-3}\cmidrule(lr){4-6}
   & $\alpha_t=1.0$ shape & $\alpha_t=0.8$ shape & $\Delta J_p$ & $\Delta J_f$ & $\Delta J$ \\
  \midrule
  1.0 & 673.199 & 674.295 & $-22.143$ & $+23.239$ & $+1.096$ \\
  0.8 & 554.664 & 550.148 & $-21.794$ & $+17.279$ & $-4.516$ \\
  \bottomrule
 \end{tabular*}
\end{table}

To distinguish the effects of geometry and wall accommodation on the resulting drag, both configurations are evaluated under each wall condition. Table~\ref{tab:novol_120km_wall_swap} shows that the $\alpha_t=0.8$ configuration has approximately 22~mN less pressure drag than the $\alpha_t=1.0$ configuration under both evaluation conditions. Its additional skin-friction drag, however, decreases from 23.24~mN under diffuse reflection to 17.28~mN at $\alpha_t=0.8$. The skin-friction-drag increase therefore outweighs the pressure-drag reduction under diffuse reflection, whereas the pressure-drag reduction dominates at $\alpha_t=0.8$. Lower tangential accommodation thus makes the longer configuration with a narrower forebody more favorable by reducing its additional skin-friction drag. This explains the configuration change in Fig.~\ref{fig:novol_mixture_comparison_a} and agrees with the adjustment directions indicated by the initial sensitivities.

\subsection{Drag--volume tradeoff and shape evolution}\label{subsec:geometry_loads}

For the volume-constrained designs obtained by solving Eq.~\eqref{eq:optimization_problem}, we examine how increasing the volume requirement affects the optimized shapes and drag at 120 and 200~km under different wall accommodation conditions. Representative compromise designs are then selected from the resulting Pareto fronts.

\begin{figure}[t]
 \centering
 \includegraphics[width=0.5248\linewidth]{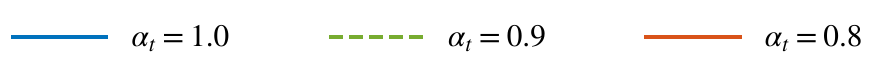}
 \par\smallskip
 \subfigure[Total drag $J$ versus $\varepsilon$ at 120~km]{%
  \includegraphics[width=0.48\linewidth]{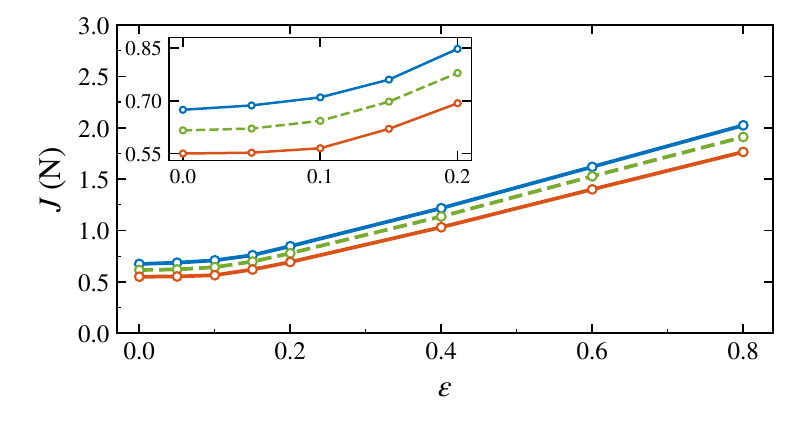}%
  \label{fig:volume_drag_a}}
 \hfill
 \subfigure[Total drag $J$ versus $\varepsilon$ at 200~km]{%
  \includegraphics[width=0.48\linewidth]{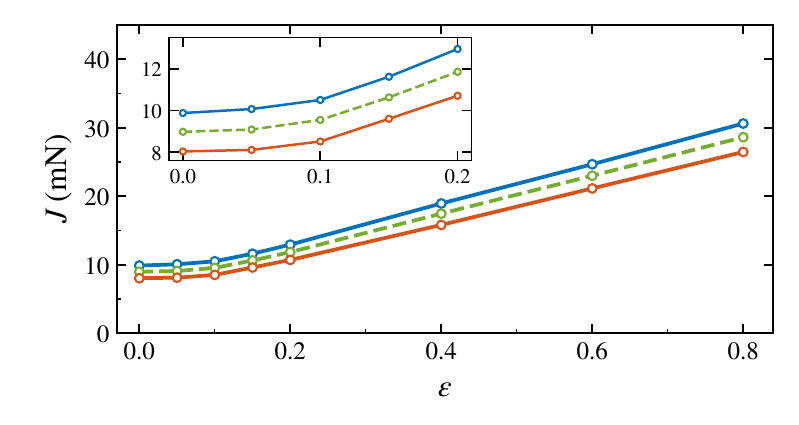}%
  \label{fig:volume_drag_b}}
 \par\medskip
 \subfigure[Pressure drag $J_p$ versus $\varepsilon$ at 120~km]{%
  \includegraphics[width=0.48\linewidth]{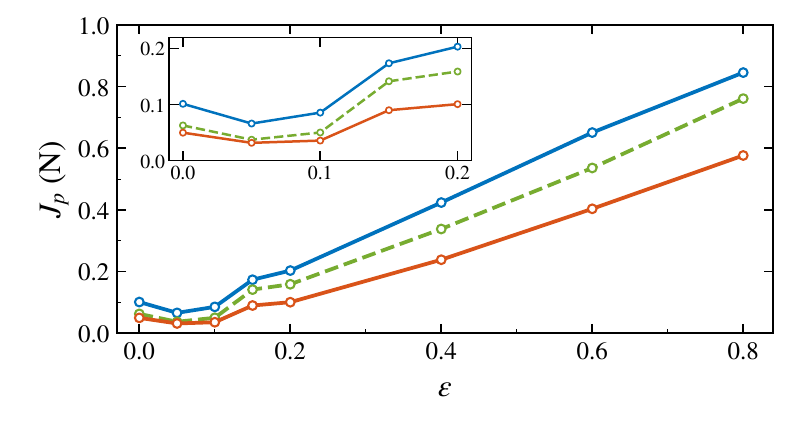}%
  \label{fig:volume_drag_c}}
 \hfill
 \subfigure[Pressure drag $J_p$ versus $\varepsilon$ at 200~km]{%
  \includegraphics[width=0.48\linewidth]{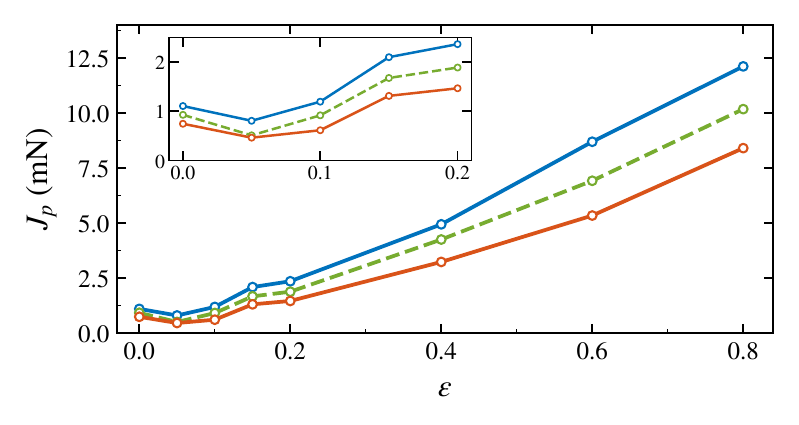}%
  \label{fig:volume_drag_d}}
 \par\medskip
 \subfigure[Skin-friction drag $J_f$ versus $\varepsilon$ at 120~km]{%
  \includegraphics[width=0.48\linewidth]{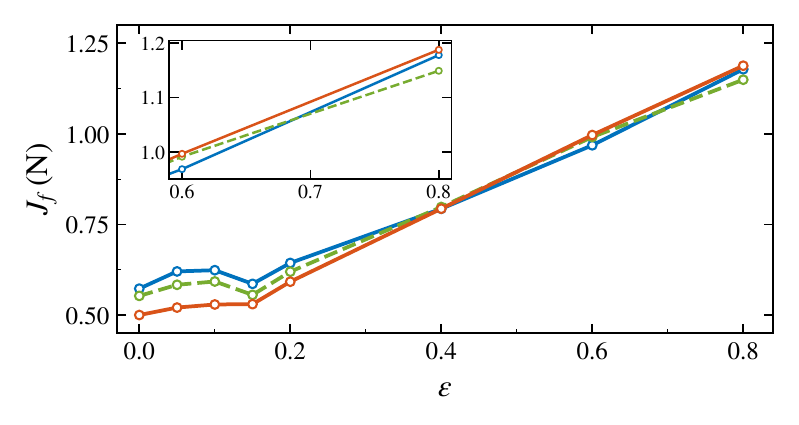}%
  \label{fig:volume_drag_e}}
 \hfill
 \subfigure[Skin-friction drag $J_f$ versus $\varepsilon$ at 200~km]{%
  \includegraphics[width=0.48\linewidth]{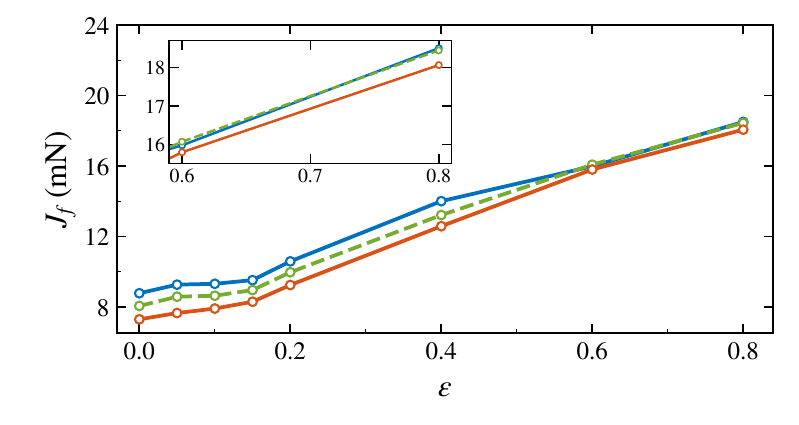}%
  \label{fig:volume_drag_f}}
  \caption{Mixture drag--volume Pareto fronts and their components as functions of $\varepsilon$.}
 \label{fig:volume_drag}
\end{figure}

Figure~\ref{fig:volume_drag} shows the mixture drag--volume Pareto fronts and the corresponding pressure and skin-friction drag components as functions of $\varepsilon$. Increasing $\varepsilon$ from 0 to 0.05 provides approximately 38\% more volume with less than 2\% additional drag across all three wall conditions, as the decrease in pressure drag partly offsets the increase in skin-friction drag. With further increases in the volume requirement, pressure drag increases and accounts for a larger fraction of the total drag. Lower $\alpha_t$ yields lower total drag throughout. However, at 120~km, the $J_f$ curves for $\alpha_t=1.0$ and $0.8$ cross as the required volume grows, whereas the $\alpha_t=0.8$ designs retain lower skin-friction drag at 200~km.

\begin{figure}[!htb]
 \centering
 \subfigure[$\alpha_t=1.0$]{%
  \includegraphics[width=0.48\linewidth]{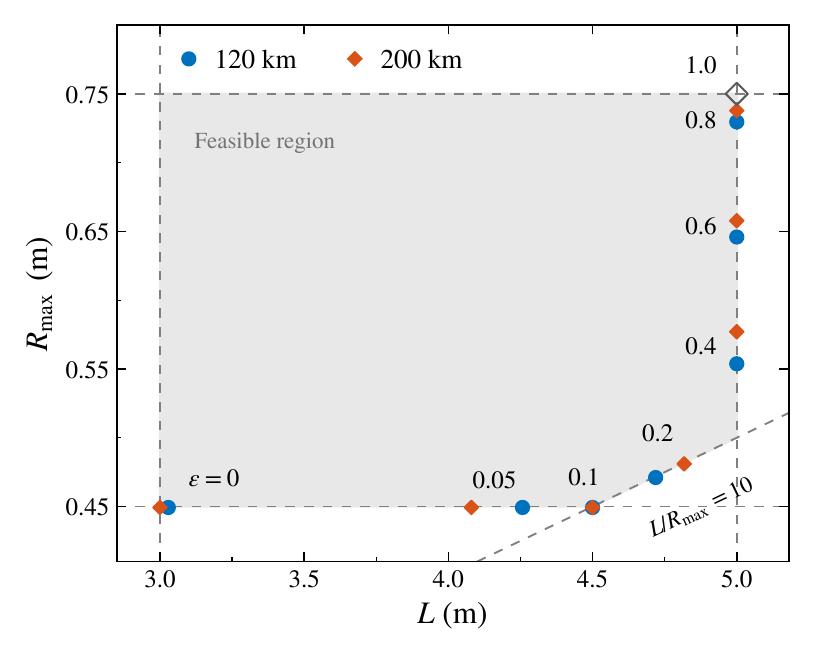}%
  \label{fig:volume_geometry_a}}
 \hfill
 \subfigure[$\alpha_t=0.8$]{%
  \includegraphics[width=0.48\linewidth]{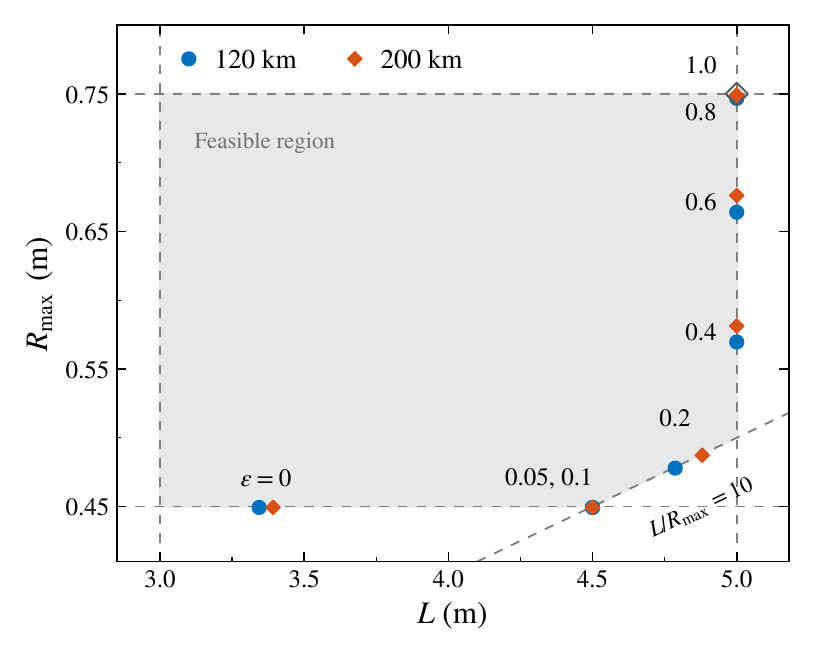}%
  \label{fig:volume_geometry_b}}
 \caption{Length and maximum radius of optimized mixture configurations at 120 and 200~km. Shading and dashed lines indicate the feasible region and its boundaries. The point at $\varepsilon=1$ represents the maximum-volume cylindrical reference configuration.}
 \label{fig:volume_geometry}
\end{figure}

\begin{figure}[!htb]
 \centering
 \subfigure[$\alpha_t=1.0$]{%
  \includegraphics[width=0.98\linewidth]{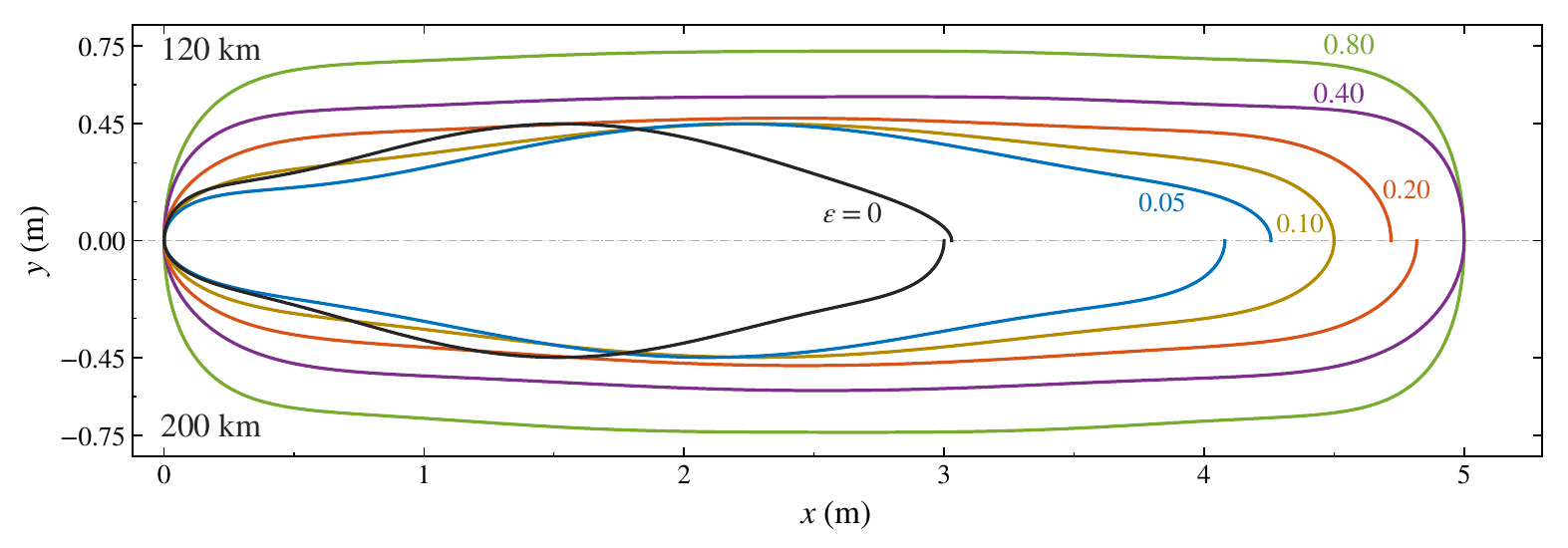}%
  \label{fig:volume_profiles_a}}
 \par\medskip
 \subfigure[$\alpha_t=0.8$]{%
  \includegraphics[width=0.98\linewidth]{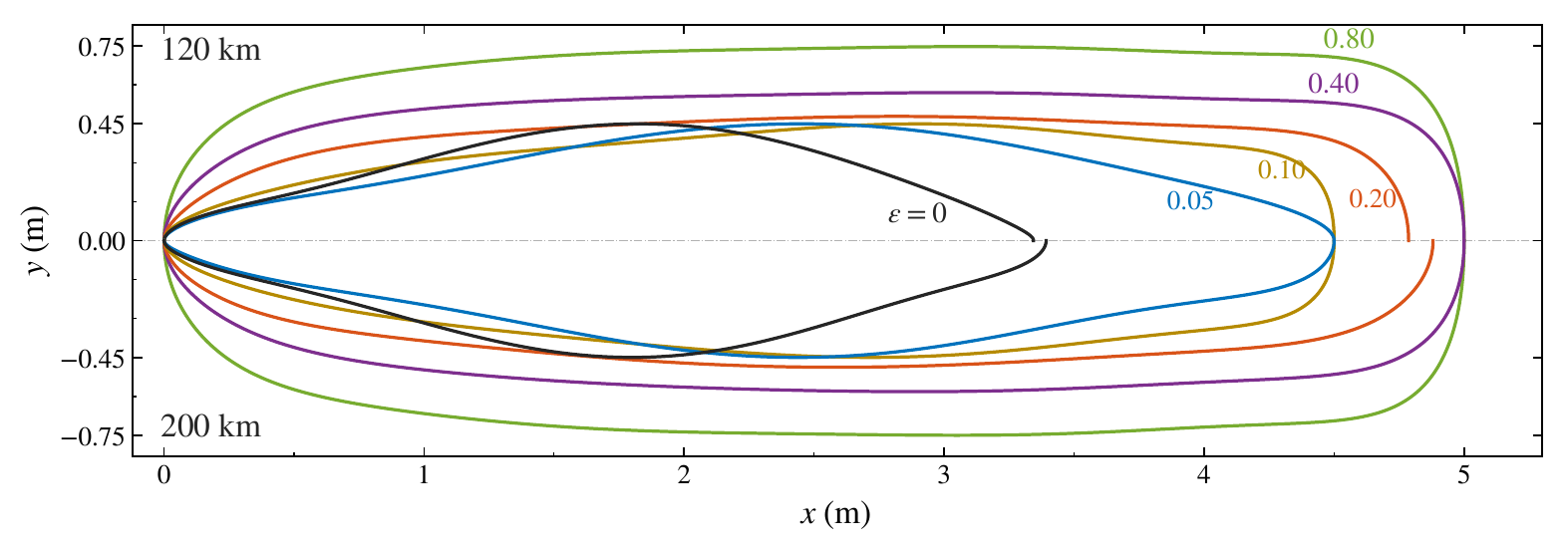}%
  \label{fig:volume_profiles_b}}
 \caption{Optimized profiles across volume requirements.}
 \label{fig:volume_profiles}
\end{figure}

The added volume is accommodated through a sequence of shape adjustments governed by the geometric constraints, as illustrated by the dimensions in Fig.~\ref{fig:volume_geometry} and the profiles in Fig.~\ref{fig:volume_profiles}. The body first extends axially while keeping $R_{\max}=0.45$~m until the slenderness ratio limit $L/R_{\max}=10$ is reached at $L=4.5$~m. Lower $\alpha_t$ favors axial extension: at both altitudes, the $\alpha_t=0.8$ designs reach this limit at $\varepsilon=0.05$, compared with $\varepsilon=0.10$ for $\alpha_t=1.0$. For $\alpha_t=0.8$, increasing $\varepsilon$ from 0.05 to 0.10 adds about 27\% volume at fixed $L$ and $R_{\max}$. Figure~\ref{fig:volume_profiles_b} shows that the forebody and afterbody become fuller while the middle section contracts, redistributing volume within the same outer dimensions. Length and maximum radius subsequently increase together along the slenderness ratio limit. During this stage, the 200~km designs are longer than those at 120~km under both wall conditions, as illustrated by the $\varepsilon=0.20$ results. At both altitudes, the optimized length reaches $L=5$~m by $\varepsilon=0.40$ for $\alpha_t=1.0$ and $0.8$; further volume growth is then accommodated through radial expansion and profile adjustment.

\begin{figure}[t]
 \centering
 \subfigure[Optimized meridional profiles]{%
  \includegraphics[width=0.98\linewidth]{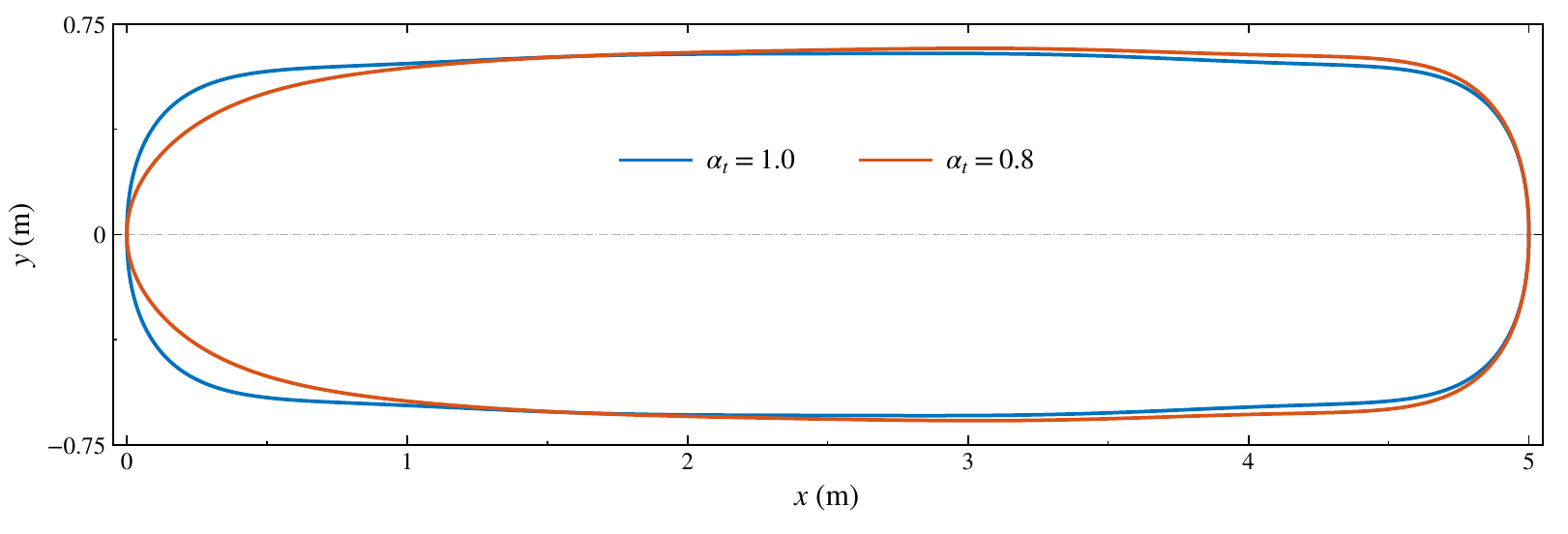}%
  \label{fig:volume_axial_loads_a}}
 \par\medskip
 \subfigure[Pressure drag per unit axial length]{%
  \includegraphics[width=0.48\linewidth]{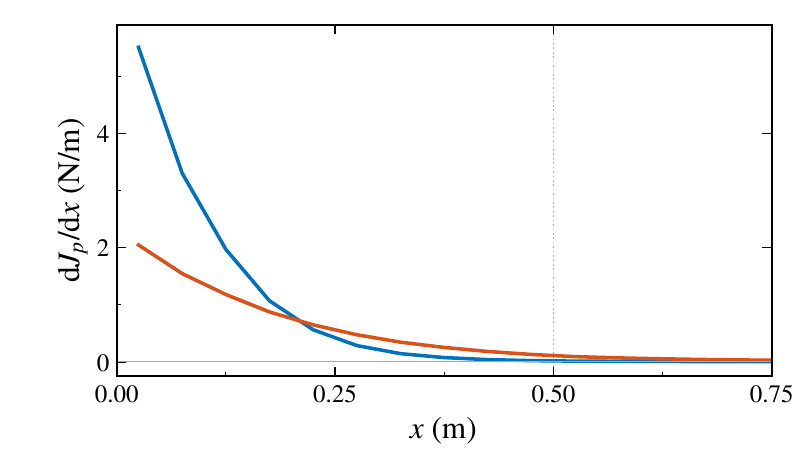}%
  \label{fig:volume_axial_loads_c}}
 \hfill
 \subfigure[Skin-friction drag per unit axial length]{%
  \includegraphics[width=0.48\linewidth]{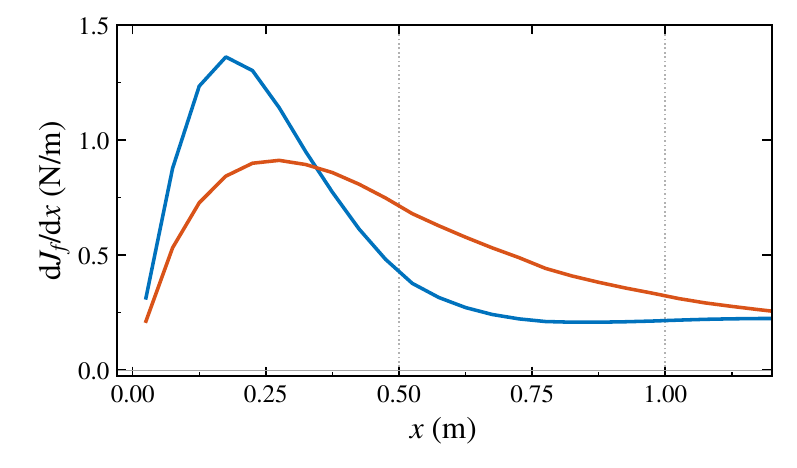}%
  \label{fig:volume_axial_loads_e}}
 \caption{Optimized profiles and axial load distributions at 120~km and $\varepsilon=0.60$, with $\alpha_t=1.0$ or $0.8$. Each load distribution uses the corresponding optimized geometry and wall condition. The pressure and skin-friction drag per unit axial length are obtained by dividing circumferential-strip forces by the strip width of 0.05~m.}
 \label{fig:volume_axial_loads}
\end{figure}

To examine the skin-friction-drag crossover at 120~km, we consider $\varepsilon=0.60$, where the configurations optimized at $\alpha_t=1.0$ and $0.8$ both have reached the length limit $L=5$~m. Figure~\ref{fig:volume_axial_loads} compares their profiles and pressure and skin-friction drag per unit axial length. The $\alpha_t=0.8$ design has a narrower forebody and a fuller afterbody. Figure~\ref{fig:volume_axial_loads_c} shows markedly lower pressure drag per unit axial length near the nose for this design, contributing to its lower total drag. Under their respective wall conditions, its skin-friction drag per unit axial length in Fig.~\ref{fig:volume_axial_loads_e} is lower near the nose but higher over $0.35<x<1.2$~m.

Cross-evaluation of the two configurations under each wall condition separates the effects of wall accommodation from those of profile adjustment. Table~\ref{tab:volume_wall_condition_decomposition} shows that the $\alpha_t=0.8$ shape has lower pressure drag but higher skin-friction drag under both evaluation conditions. Under fully diffuse reflection, the skin-friction-drag increase exceeds the pressure-drag reduction, raising total drag by 33.08~mN. At $\alpha_t=0.8$, the pressure-drag reduction outweighs the skin-friction-drag increase, lowering total drag by 20.91~mN. This reversal is mainly due to the decrease in the skin-friction-drag difference from 273.36 to 228.71~mN. For the $\alpha_t=1.0$ shape, lowering $\alpha_t$ reduces skin-friction drag. However, at $\alpha_t=0.8$, the change to the profile optimized for this wall condition increases skin-friction drag by more than this reduction, explaining the crossover in Fig.~\ref{fig:volume_drag_e}. Under their respective wall conditions, the pressure-drag reduction outweighs the net skin-friction-drag increase, yielding lower total drag. Wall accommodation therefore influences the preferred radial profile even when both configurations have reached the length limit.

\begin{table}[t]
 \centering
 \caption{Cross-evaluation of the optimized configurations at 120~km and $\varepsilon=0.60$. Rows specify the evaluation $\alpha_t$; drag differences are the $\alpha_t=0.8$ shape minus the $\alpha_t=1.0$ shape.}
 \label{tab:volume_wall_condition_decomposition}
 \small
 \setlength{\tabcolsep}{6pt}
 \renewcommand{\arraystretch}{1.15}
 \begin{tabular*}{\linewidth}{@{\extracolsep{\fill}}cccccc@{}}
  \toprule
  \multirow{2}{*}{$\alpha_t$} & \multicolumn{2}{c}{Total drag $J$ (mN)} & \multicolumn{3}{c}{Drag change (mN)} \\
  \cmidrule(lr){2-3}\cmidrule(lr){4-6}
   & $\alpha_t=1.0$ shape & $\alpha_t=0.8$ shape & $\Delta J_p$ & $\Delta J_f$ & $\Delta J$ \\
  \midrule
  1.0 & 1619.353 & 1652.431 & $-240.281$ & $+273.358$ & $+33.078$ \\
  0.8 & 1421.145 & 1400.231 & $-249.625$ & $+228.711$ & $-20.914$ \\
  \bottomrule
 \end{tabular*}
\end{table}

Based on the shape of the Pareto fronts in Fig.~\ref{fig:volume_drag}, we apply the knee-point criterion~\cite{deb2011knee} to select representative compromise configurations. For all six cases, the knee occurs at $\varepsilon=0.10$, corresponding to $V_{\mathrm{req}}=1.814~\mathrm{m^3}$. At this volume requirement, the lower bound on maximum radius and the slenderness ratio limit are both active, as shown in Fig.~\ref{fig:volume_geometry}. Before the knee, drag increases relatively slowly with volume; beyond it, the drag increase per unit added volume becomes markedly larger. At both altitudes, the knee-point configurations reduce drag by approximately 30--41\% relative to the initial capsule under the same atmospheric and wall conditions.

\subsection{Atmospheric effects on optimized shapes}\label{subsec:altitude_response}

For the same volume requirement and wall condition, we compare the configurations optimized at 120 and 200~km to examine how their radial-profile differences affect pressure drag, skin-friction drag, and the surface-load distributions. The comparisons cover $\alpha_t=1.0$ and $0.8$ at $\varepsilon=0.10$ and $0.60$, corresponding to the regimes limited by slenderness ratio and length, respectively. Each configuration is evaluated in both atmospheric environments, and Table~\ref{tab:cross_altitude_evaluation} presents the total drag and its component differences.

\begin{table}[!htbp]
 \centering
 \caption{Cross-altitude evaluation of optimized mixture configurations. Each row uses the indicated $\alpha_t$ and evaluation altitude $h$; the two $J$ columns identify the altitude at which each shape was optimized. At each $\varepsilon$ and $\alpha_t$, changes are evaluated as the 200~km shape minus the 120~km shape in the same environment.}
 \label{tab:cross_altitude_evaluation}
 \small
 \setlength{\tabcolsep}{3pt}
 \renewcommand{\arraystretch}{1.15}
 \begin{tabular*}{\linewidth}{@{\extracolsep{\fill}}cccrrrrr@{}}
  \toprule
  \multirow{2}{*}{$\varepsilon$} & \multirow{2}{*}{$\alpha_t$} & \multirow{2}{*}{$h$ (km)} & \multicolumn{2}{c}{Total drag $J$ (mN)} & \multicolumn{3}{c}{Drag change (mN)} \\
  \cmidrule(lr){4-5}\cmidrule(lr){6-8}
   & & & \multicolumn{1}{c}{120~km shape} & \multicolumn{1}{c}{200~km shape} & \multicolumn{1}{c}{$\Delta J_p$} & \multicolumn{1}{c}{$\Delta J_f$} & \multicolumn{1}{c}{$\Delta J$} \\
  \midrule
  \multirow{4}{*}{0.10} & \multirow{2}{*}{1.0} & 120 & 709.560 & 709.894 & $-0.752$ & $+1.087$ & $+0.335$ \\
   & & 200 & 10.506 & 10.503 & $-0.013$ & $+0.011$ & $-0.003$ \\
   & \multirow{2}{*}{0.8} & 120 & 565.136 & 567.520 & $+5.304$ & $-2.920$ & $+2.384$ \\
   & & 200 & 8.528 & 8.518 & $+0.077$ & $-0.087$ & $-0.010$ \\
  \addlinespace
  \multirow{4}{*}{0.60} & \multirow{2}{*}{1.0} & 120 & 1619.353 & 1627.848 & $-55.809$ & $+64.304$ & $+8.495$ \\
   & & 200 & 24.765 & 24.675 & $-0.848$ & $+0.758$ & $-0.090$ \\
   & \multirow{2}{*}{0.8} & 120 & 1400.231 & 1405.239 & $-35.424$ & $+40.432$ & $+5.008$ \\
   & & 200 & 21.244 & 21.143 & $-0.514$ & $+0.413$ & $-0.101$ \\
  \bottomrule
 \end{tabular*}
\end{table}

At $\varepsilon=0.10$, the configurations have the same length and maximum radius but different radial profiles. Under diffuse reflection, the 200~km configuration has lower pressure drag and higher skin-friction drag than the 120~km configuration in both evaluation environments. In contrast, at $\alpha_t=0.8$, its fuller forebody is accompanied by higher pressure drag and lower skin-friction drag. At $\varepsilon=0.60$, both configurations reach the length limit, and their differences arise from radial-profile adjustments. The 200~km configuration has lower pressure drag and higher skin-friction drag under both wall conditions and in both evaluation environments.

\begin{figure}[!htbp]
 \centering
 \subfigure[Shear coefficient $C_{f,r}$ and profiles at 120~km]{%
  \includegraphics[width=0.48\linewidth]{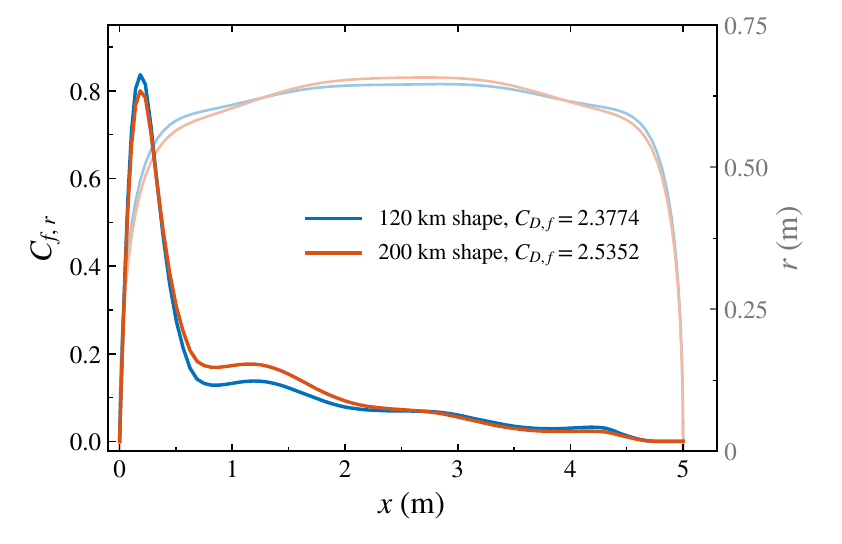}%
  \label{fig:cross_altitude_radius_weighted_a}}
 \hfill
 \subfigure[Shear coefficient $C_{f,r}$ and profiles at 200~km]{%
  \includegraphics[width=0.48\linewidth]{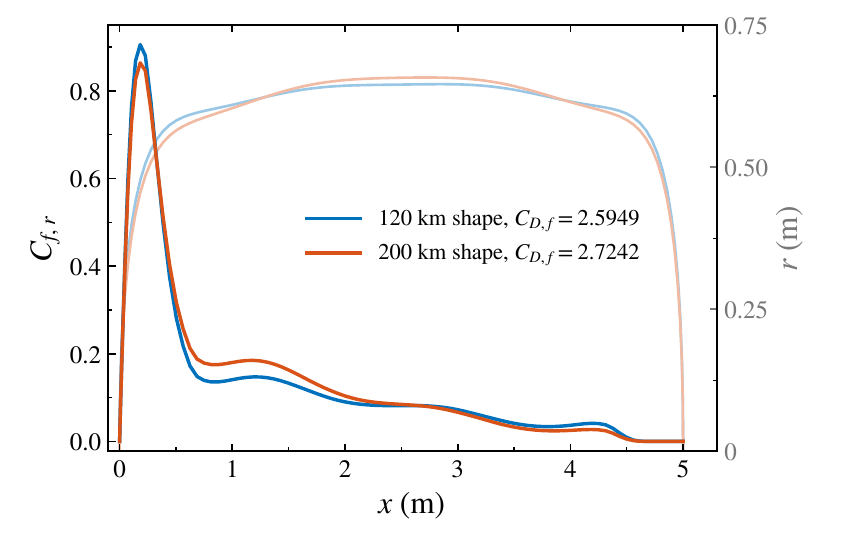}%
  \label{fig:cross_altitude_radius_weighted_b}}
 \par\medskip
 \subfigure[Normal-stress coefficient $C_{p,r}$ versus radius for the 120~km environment.]{%
  \includegraphics[width=0.48\linewidth]{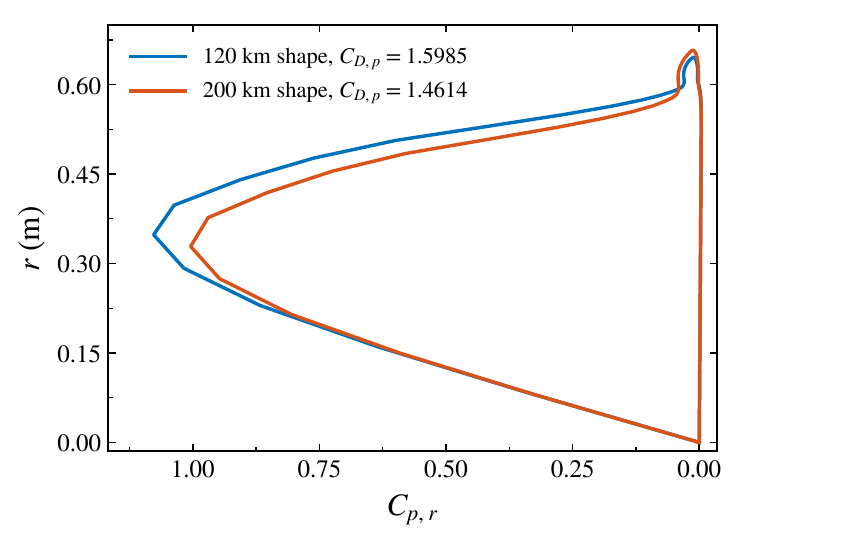}%
  \label{fig:cross_altitude_radius_weighted_c}}
 \hfill
 \subfigure[Normal-stress coefficient $C_{p,r}$ versus radius for the 200~km environment.]{%
  \includegraphics[width=0.48\linewidth]{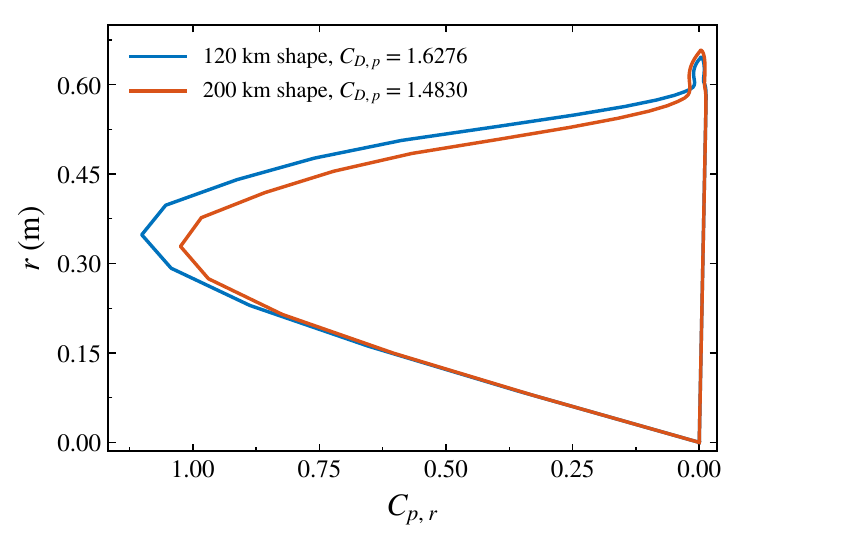}%
  \label{fig:cross_altitude_radius_weighted_d}}
 \caption{Radius-weighted surface loads at $\varepsilon=0.60$ and $\alpha_t=1.0$. In (a,b), the lighter curves show the meridional profiles $r(x)$ on the right axis, while the darker curves show $C_{f,r}$ on the left axis. The surface-load curves are nodally interpolated along the upper meridian ($z=0$, $y\geq0$), whereas the drag coefficients in the legends are integrated over the complete surface.}
 \label{fig:cross_altitude_radius_weighted}
\end{figure}

Figure~\ref{fig:cross_altitude_radius_weighted} relates these drag differences to the profiles and local surface loads at $\varepsilon=0.60$ and $\alpha_t=1.0$. The integrated drag coefficients are based on the free-stream dynamic pressure and the reference area $A_{\mathrm{ref}}=\pi R_0^2$. The radius-weighted normal-stress coefficient $C_{p,r}$ and shear-stress coefficient $C_{f,r}$ are defined as
\begin{equation}
 C_{p,r}=\frac{r}{R_0}\frac{p_n-p_\infty}{\tfrac12\rho_\infty U_\infty^2},
 \qquad
 C_{f,r}=\frac{r}{R_0}\frac{\sigma_\ell}{\tfrac12\rho_\infty U_\infty^2},
\label{eq:radius_weighted_coefficients}
\end{equation}
where $\sigma_\ell$ is the mixture shear traction along the meridian, positive toward increasing $x$. The area under the $C_{f,r}$--$x$ curve and the signed area of the $C_{p,r}$--$r$ loop traced from nose to tail are proportional to the skin-friction and pressure drag coefficients, respectively.

The 200~km configuration has a narrower forebody and a fuller middle section. Figures~\ref{fig:cross_altitude_radius_weighted_a} and~\ref{fig:cross_altitude_radius_weighted_b} show that its lower near-nose shear peak is accompanied by higher $C_{f,r}$ over $0.5<x<2$~m, consistent with its higher integrated skin-friction drag. Meanwhile, the smaller area enclosed by its $C_{p,r}$--$r$ curves in Figures~\ref{fig:cross_altitude_radius_weighted_c} and~\ref{fig:cross_altitude_radius_weighted_d} corresponds to lower pressure drag in both environments. The local distributions thus identify the surface regions associated with the opposing component changes.

Although the pressure- and skin-friction-drag differences reported in Table~\ref{tab:cross_altitude_evaluation} partly cancel, giving the two configurations similar total drag in the same environment, their radial profiles and local surface-load distributions differ. These comparisons identify which drag components and surface regions contribute to drag reduction and which introduce additional drag, providing a basis for assessing measures that primarily act on a particular drag component or surface region. Furthermore, despite the small differences in total drag, the adjoint optimization captures subtle profile adjustments and their associated changes in surface loading, demonstrating its effectiveness in fine aerodynamic shape optimization.

\subsection{Species-resolved drag analysis}\label{subsec:species_response}

\begin{figure}[!htbp]
 \centering
 \setlength{\subfigtopskip}{2pt}
 \includegraphics[width=0.525135\linewidth]{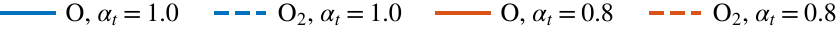}
 \par\vspace{1pt}
 \subfigure[Pressure drag-coefficient ratios at 120~km]{%
  \includegraphics[width=0.48\linewidth]{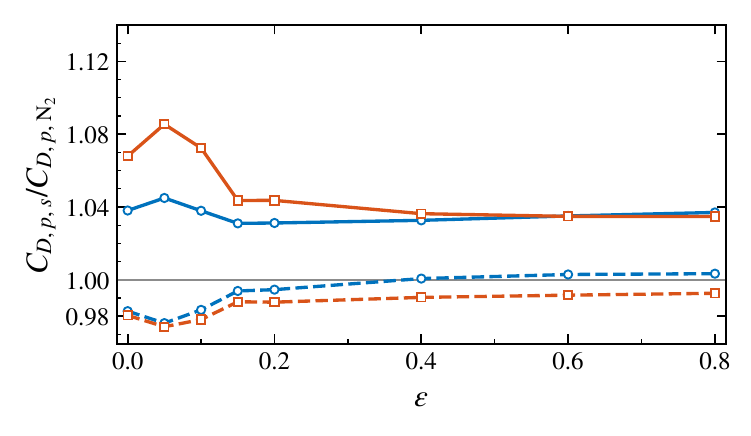}%
  \label{fig:species_coefficients_a}}
 \hfill
 \subfigure[Pressure drag-coefficient ratios at 200~km]{%
  \includegraphics[width=0.48\linewidth]{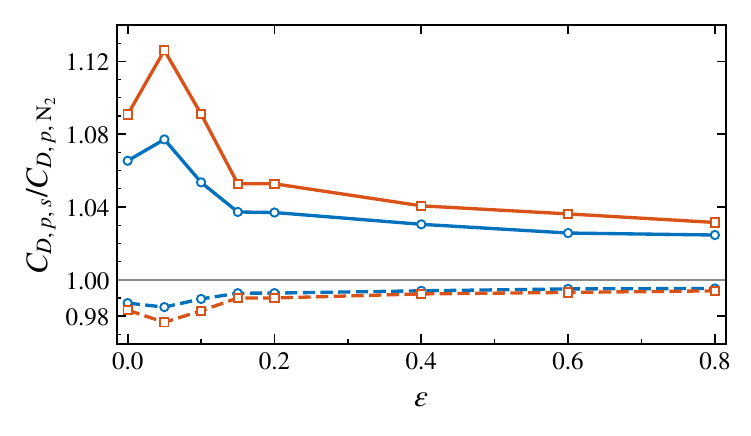}%
  \label{fig:species_coefficients_b}}
 \par\smallskip
 \subfigure[Skin-friction drag-coefficient ratios at 120~km]{%
  \includegraphics[width=0.48\linewidth]{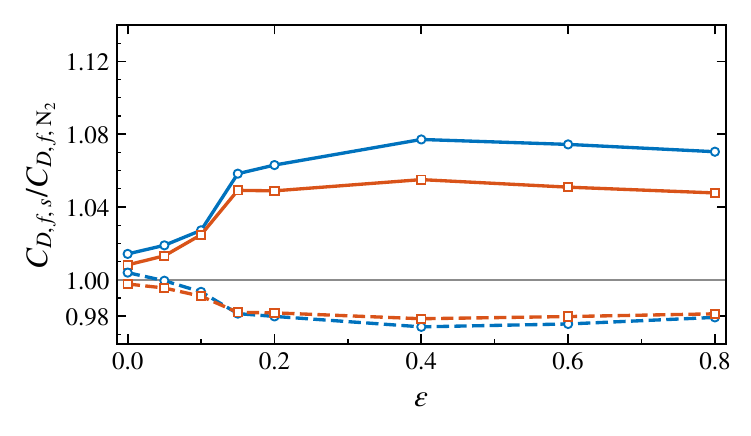}%
  \label{fig:species_coefficients_c}}
 \hfill
 \subfigure[Skin-friction drag-coefficient ratios at 200~km]{%
  \includegraphics[width=0.48\linewidth]{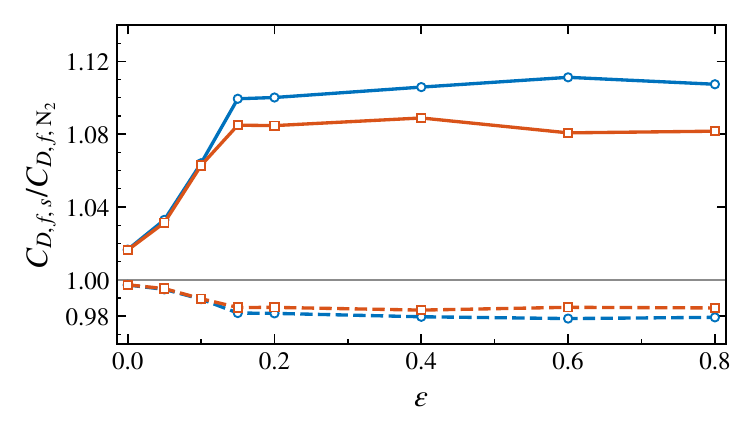}%
  \label{fig:species_coefficients_d}}
 \par\smallskip
 \subfigure[\(\mathrm d\Delta C_{D,f,s}/\mathrm dx\) at 120~km]{%
  \includegraphics[width=0.48\linewidth]{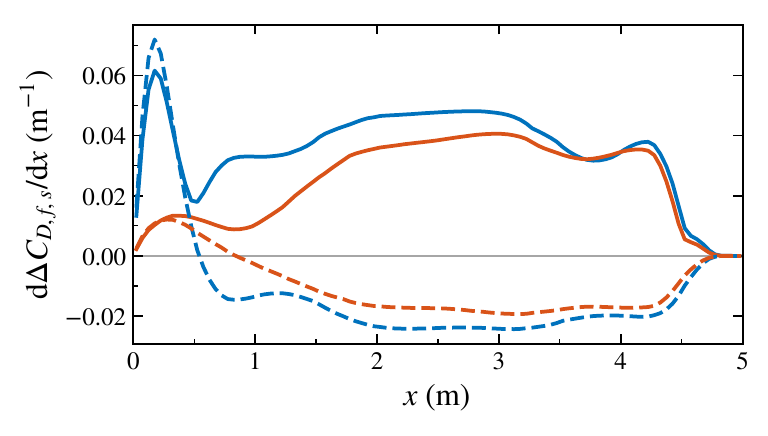}%
  \label{fig:species_coefficients_e}}
 \hfill
 \subfigure[\(\mathrm d\Delta C_{D,f,s}/\mathrm dx\) at 200~km]{%
  \includegraphics[width=0.48\linewidth]{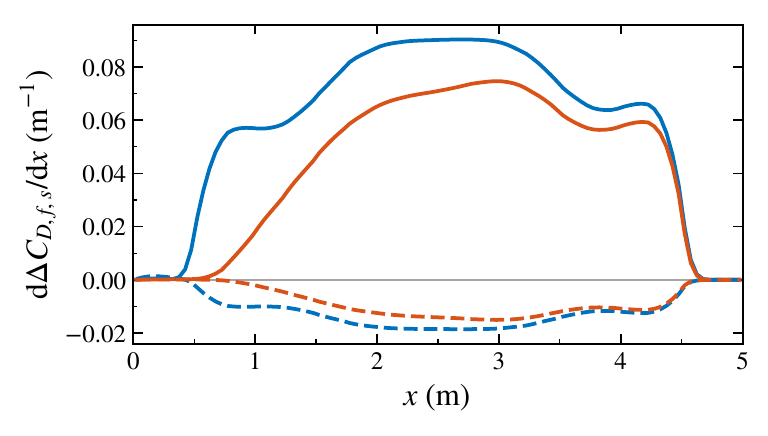}%
  \label{fig:species_coefficients_f}}
  \caption{Species-resolved drag for optimized mixture configurations. Panels (a--d) show coefficient ratios relative to $\mathrm{N_2}$, and panels (e,f) show the axial distributions of $\mathrm{d}\Delta C_{D,f,s}/\mathrm{d}x$ at $\varepsilon=0.60$, where $\Delta C_{D,f,s}=C_{D,f,s}-C_{D,f,\mathrm{N_2}}$. For (e,f), the species axial shear stresses are integrated over full circumferential strips of axial width 0.05 m.}
 \label{fig:species_coefficients}
\end{figure}

To examine how individual species contribute to the drag of the optimized mixture configurations, we compare their responses to geometry and wall accommodation using the species drag coefficients:
\begin{equation}
 C_{D,s}=\frac{2J_s}{\rho_{s,\infty}U_\infty^2A_{\mathrm{ref}}}.
\label{eq:species_drag_coefficients}
\end{equation}
The same normalization applies to the pressure and skin-friction drag components.

Figures~\ref{fig:species_coefficients_a}--\ref{fig:species_coefficients_d} show how the species drag-coefficient ratios vary with $\varepsilon$. The O-to-$\mathrm{N_2}$ pressure drag-coefficient ratio peaks near $\varepsilon=0.05$, with a higher peak at $\alpha_t=0.8$ than at $\alpha_t=1.0$. The relative differences in skin-friction drag coefficients become more pronounced at larger volume requirements, with the O coefficient exceeding that of $\mathrm{N_2}$ and the $\mathrm{O_2}$ coefficient remaining lower. In this range, reducing $\alpha_t$ from 1.0 to 0.8 lowers the O-to-$\mathrm{N_2}$ skin-friction drag-coefficient ratio and slightly raises the $\mathrm{O_2}$-to-$\mathrm{N_2}$ ratio.

To relate these integrated differences to the local surface loads, Figures~\ref{fig:species_coefficients_e} and~\ref{fig:species_coefficients_f} show the axial distributions of the skin-friction drag-coefficient differences at $\varepsilon=0.60$. At 120~km, positive near-nose peaks occur for both O and $\mathrm{O_2}$ relative to $\mathrm{N_2}$, particularly under diffuse reflection, whereas the corresponding peaks at 200~km are much weaker. Farther downstream, over the nearly flow-aligned region $1<x<4~\mathrm m$, O has higher normalized skin-friction drag per unit axial length than $\mathrm{N_2}$, while $\mathrm{O_2}$ has lower values at both altitudes and under both wall conditions. These local distributions help explain the integrated coefficient difference in Fig.~\ref{fig:species_coefficients_c}. For $\mathrm{O_2}$ at 120~km under diffuse reflection, for example, the positive near-nose contribution is outweighed by the negative contributions farther downstream.

\begin{figure}[!t]
 \centering
 \includegraphics[width=0.7777\linewidth]{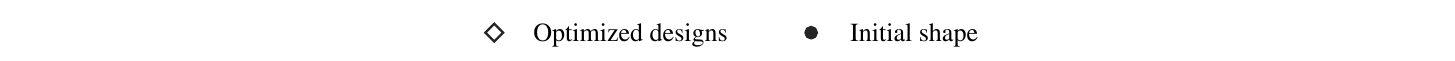}
 \par\smallskip
 \subfigure[$\alpha_t=1.0$]{%
  \includegraphics[width=0.48\linewidth]{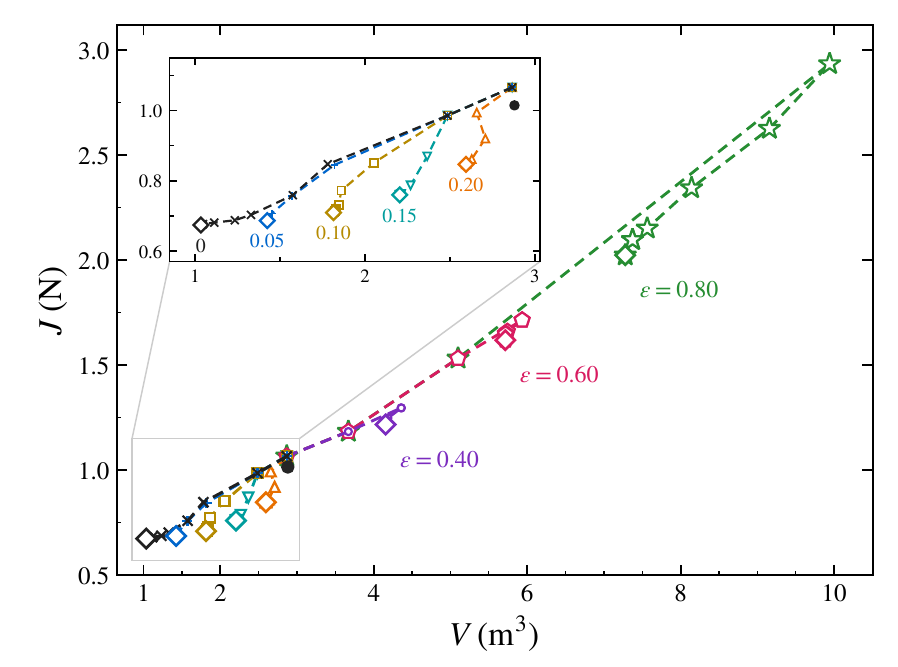}%
  \label{fig:optimization_history_a}}
 \hfill
 \subfigure[$\alpha_t=0.8$]{%
  \includegraphics[width=0.48\linewidth]{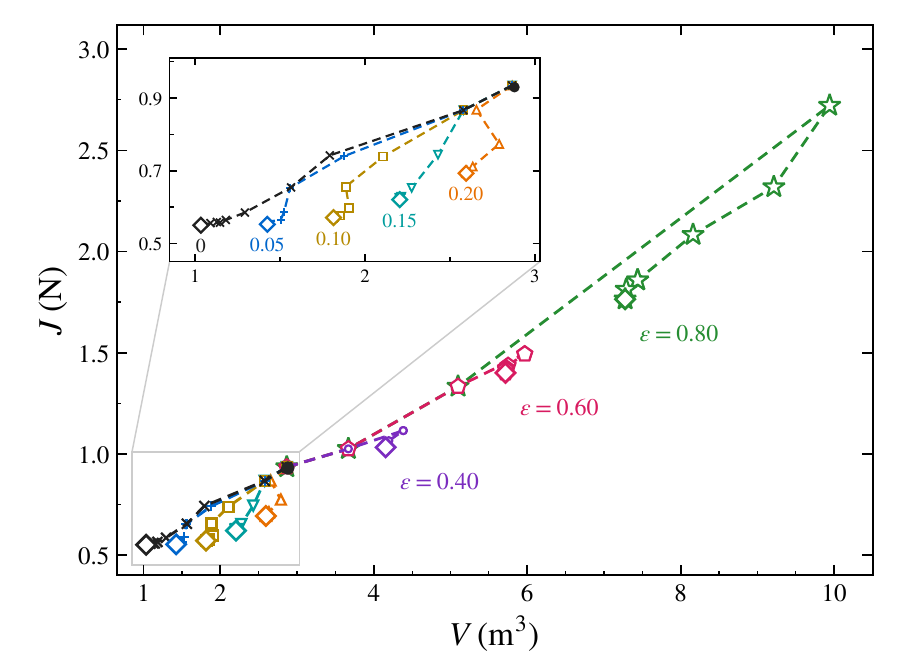}%
  \label{fig:optimization_history_b}}
 \caption{Optimization trajectories for individual Pareto points at 120~km.}
 \label{fig:optimization_history}
\end{figure}

Together, these results show that the relative species contributions to drag vary with geometry and wall accommodation even when the free-stream composition remains fixed. This variation is reflected in both the integrated drag coefficients and the local surface-load distributions, highlighting the importance of multi-species modeling in satellite drag optimization.


\subsection{Optimization performance}\label{subsec:optimization_history}

The optimization trajectories and computational cost are examined to assess the performance of the adjoint-based method under different volume constraints. Figure~\ref{fig:optimization_history} shows the optimization trajectories at 120~km for $\alpha_t=1.0$ and $0.8$ under different prescribed volume requirements, with the final solutions forming the drag--volume Pareto fronts. At low volume requirements, the trajectories move toward smaller volumes and lower drag. At larger volume requirements, the initial shape must expand to meet the volume constraint, increasing drag. For example, at $\varepsilon=0.80$, volume and drag initially increase as the body extends axially and expands radially. After the length reaches its upper bound, continued radial expansion takes the volume above the requirement. Subsequent profile adjustments reduce volume and drag while keeping the length at its upper bound. Intermediate designs can temporarily violate the geometric constraints, whereas the converged designs satisfy all prescribed constraints. Drag therefore need not decrease monotonically during the constrained optimization.

Each single-point optimization converges in approximately 10 design evaluations. Each optimization takes approximately 0.9~h using 384 CPU cores on a cluster equipped with AMD EPYC 7452 processors, demonstrating the computational efficiency of the adjoint-gradient method for 3D multi-species shape optimization.

\section{Conclusions}\label{sec:conclusions}

In summary, a continuous adjoint method has been developed for constrained satellite drag optimization in multi-species rarefied gas flows. It is found that geometric constraints, gas--surface interactions, and atmospheric conditions jointly govern the preferred satellite configurations:
\begin{itemize}
    \item  At low volume requirements, axial extension and profile adjustment accommodate additional volume with little drag increase, as the pressure-drag reduction partly offsets the skin-friction-drag increase. As the required volume grows, length and maximum radius increase together along the slenderness-ratio limit. Once the length limit is reached, further volume growth relies on radial expansion and profile adjustment. The Pareto fronts share a common knee where the lower bound on maximum radius and the slenderness-ratio limit are both active. Beyond this knee, the drag cost of additional volume rises markedly, making the knee configurations favorable compromises between enclosed volume and drag. These configurations reduce drag by approximately 30--41\% relative to the initial capsule.
    
    \item Reducing the tangential momentum accommodation coefficient favors axial extension and aft volume redistribution by lowering the associated skin-friction-drag cost. The pressure-drag reduction associated with these shape adjustments is outweighed by the additional skin-friction drag under diffuse reflection, but dominates at lower accommodation, reversing the total-drag ranking of the optimized configurations. This effect persists at the length limit, where wall accommodation continues to influence the preferred radial profile.
    
    \item Atmospheric conditions affect the optimized radial profiles and local surface-load distributions, although the configurations optimized at the two altitudes exhibit similar total drag under the same evaluation conditions, as their pressure- and skin-friction-drag differences partly cancel. The drag-component and local-load analyses reveal where the profile adjustments reduce drag and where they introduce additional drag, exposing differences that are not apparent from the total drag alone. Species-resolved contributions also vary with geometry and wall accommodation, and the relative differences in species skin-friction drag coefficients become more pronounced at larger volume requirements.

\end{itemize}

\section*{Data availability}
Data will be made available on request.

\section*{Declaration of competing interest}
The authors declare that they have no known competing financial interests or personal relationships that could have appeared to influence the work reported in this paper.

\section*{Acknowledgments}
This work is supported by the National Natural Science Foundation of China (125B2052). The authors acknowledge
the computing resources from the Center for Computational Science and Engineering at the Southern University of Science and Technology.

\appendix
\section{Details of the multispecies kinetic model}\label{app:mixture_model}
\setcounter{table}{0}

We summarize the target distributions and collision parameters of the multispecies kinetic model used in Eq.~\eqref{eq:mixture_kinetic}. The formulations for intra-species collisions and inter-species collisions are presented first, followed by species-specific properties and transport parameters.

\subsection{Model definitions}\label{app:mixture_moments}

Following the kientic model of Li \textit{et al.},
the target distribution in Eq.~\eqref{eq:mixture_kinetic} reads \cite{li2024kinetic}
\begin{equation}
\begin{aligned}
 g_{sr}&=\mathcal M_{sr}
 \left[1+\frac{\widehat T_{sr}-T_s}{T_s}
       \left(\frac{|\bm{c}_{sr}|^2}{2\theta_s}-\frac32\right)
 +\frac{\widehat{\bm q}_{sr}\cdot\bm{c}_{sr}}{5\rho_s\theta_s^2}
       \left(\frac{|\bm{c}_{sr}|^2}{\theta_s}-5\right)\right],\\
 \mathcal M_{sr}&=\frac{\rho_s}{(2\pi\theta_s)^{3/2}}
       \exp\!\left(-\frac{|\bm{c}_{sr}|^2}{2\theta_s}\right),
 \qquad \bm{c}_{sr}=\bm{\xi}-\widehat{\bm u}_{sr},
\end{aligned}
\label{eq:mixture_target}
\end{equation}
where $\theta_s=k_BT_s/m_s$.
For intra-species collisions, $\widehat{\bm u}_{ss}=\bm u_s$, $\widehat T_{ss}=T_s$, and $\widehat{\bm q}_{ss}=(1-\mathrm{Pr}_s)\bm q_s$, so that Eq.~\eqref{eq:mixture_target} reduces to the Shakhov target~\cite{Shakhov_S}, with $\mathrm{Pr}_s=2/3$.

For inter-species collisions, with $\Delta\bm u_{sr}=\bm u_s-\bm u_r$, the auxiliary states are
\begin{equation}
\begin{aligned}
 A_{sr}&=\rho_s\tau_{rs}+\rho_r\tau_{sr},
 \qquad B_{sr}=n_s\tau_{rs}+n_r\tau_{sr},\\
 \widehat{\bm u}_{sr}
 &=\bm u_s-\frac{a_{sr}\rho_r\tau_{sr}}{A_{sr}}\Delta\bm u_{sr},\\
 \widehat T_{sr}
 &=T_s-\frac{n_r\tau_{sr}}{B_{sr}}
 \bigl[c_{sr}(T_s-T_r)+d_{sr}|\Delta\bm u_{sr}|^2\bigr]-\frac{\rho_s\rho_r\tau_{sr}\tau_{rs}}{3k_BB_{sr}A_{sr}}
  a_{sr}(a_{sr}-2)|\Delta\bm u_{sr}|^2,\\
 \widehat{\bm q}_{sr}&=(1-\mathrm{Pr}_{sr})\bm q_s.
\end{aligned}
\label{eq:pair_states}
\end{equation}
The collision model conserves the mass of each species and the total momentum and translational energy of the mixture.

The relaxation times and heat-flux relaxation parameters are
\begin{equation}
 \tau_{ss}=\frac{\mu_s(T_s)}{p_s},\qquad
 \tau_{sr}=\frac{n_s\tau_{ss}}{n_r\phi_{sr}},\qquad
 \mathrm{Pr}_{sr}=\varphi_{sr}\mathrm{Pr}_s,
\label{eq:relaxation_parameters}
\end{equation}
where $p_s=n_sk_BT_s$ is the species pressure, $\mu_s$ is the species viscosity, and $\phi_{sr}$ and $\varphi_{sr}$ are transport calibration parameters.

The exchange coefficients $a_{sr}$, $c_{sr}$, and $d_{sr}$ are evaluated using the local pair temperature
\begin{equation}
 T_{sr}=\frac{n_sT_s+n_rT_r}{n_s+n_r}
 +\frac{\rho_s\rho_r|\Delta\bm u_{sr}|^2}
 {3k_B(\rho_s+\rho_r)(n_s+n_r)}.
\label{eq:pair_temperature}
\end{equation}
With the reduced mass $m_{sr}=m_sm_r/(m_s+m_r)$, the momentum- and energy-exchange coefficients are
\begin{equation}
\begin{aligned}
 a_{sr}&=\frac{2(5-2\omega_{sr})d_{\mathrm{ref},sr}^{\,2}A_{sr}}{3m_sm_r}
 \sqrt{2\pi m_{sr}k_BT_{\mathrm{ref}}}
 \left(\frac{T_{sr}}{T_{\mathrm{ref}}}\right)^{1-\omega_{sr}},\\
 \lambda_{sr}&=\frac{a_{sr}(m_s+m_r)}{A_{sr}},
 \qquad c_{sr}=\frac{2\lambda_{sr}m_sm_r}{(m_s+m_r)^2}B_{sr},\\
 d_{sr}&=\frac{\lambda_{sr}m_sm_r}{3k_B(m_s+m_r)^2}
 \left[\lambda_{sr}(n_r\rho_r\tau_{sr}^2-n_s\rho_s\tau_{rs}^2)
       -2(\rho_r\tau_{sr}-\rho_s\tau_{rs})\right].
\end{aligned}
\label{eq:exchange_coefficients}
\end{equation}

\subsection{Transport parameters}\label{app:mixture_transport}

The species viscosity follows the power law
\begin{equation}
 \mu_s(T)=\mu_{\mathrm{ref},s}
       \left(\frac{T}{T_{\mathrm{ref}}}\right)^{\omega_s},
 \qquad T_{\mathrm{ref}}=273.15~\mathrm K.
\label{eq:viscosity_powerlaw}
\end{equation}
Table~\ref{tab:species_properties} lists the variable hard sphere (VHS) reference diameters and viscosity exponents for $\mathrm{N_2}$, O, and $\mathrm{O_2}$ adopted from Table~I of Civrais et al.~\cite{civrais2024quantum}, together with the corresponding reference viscosities.

\begin{table}[htbp]
 \centering
 \caption{Species properties at $T_{\mathrm{ref}}=273.15$~K. Here $M_s$ denotes the molar mass.}
 \label{tab:species_properties}
 \small
 \begin{tabular}{ccccc}
  \toprule
  \multirow{2}{*}{Species} & $M_s$ & $d_{\mathrm{ref},s}$
  & \multirow{2}{*}{$\omega_s$} & $\mu_{\mathrm{ref},s}$ \\
  & ($\mathrm{g/mol}$) & (m) & & ($\mathrm{Pa\,s}$) \\
  \midrule
  $\mathrm{N_2}$ & 28.0134 & $4.17\times10^{-10}$ & 0.74 & $1.6588\times10^{-5}$ \\
  O & 15.9994 & $3.00\times10^{-10}$ & 0.80 & $2.5632\times10^{-5}$ \\
  $\mathrm{O_2}$ & 31.9988 & $4.07\times10^{-10}$ & 0.77 & $1.9141\times10^{-5}$ \\
  \bottomrule
 \end{tabular}
\end{table}

For unlike collisions,
\begin{equation}
 d_{\mathrm{ref},sr}=\frac{d_{\mathrm{ref},s}+d_{\mathrm{ref},r}}{2},
 \qquad \omega_{sr}=\frac{\omega_s+\omega_r}{2}.
\label{eq:unlike_vhs}
\end{equation}
At $T_{\mathrm{ref}}$, $\phi_{sr}$ and $\varphi_{sr}$ are fitted to the composition-dependent Chapman--Enskog viscosity and thermal conductivity of binary VHS mixtures, respectively~\cite{li2024kinetic}. The fitted values in Table~\ref{tab:cross_parameters} are held constant in the flow calculations.

\begin{table}[htbp]
 \centering
 \caption{inter-species relaxation parameters; the first column specifies the order $s$--$r$.}
 \label{tab:cross_parameters}
 \small
 \begin{tabular}{ccccc}
  \toprule
  Pair $s$--$r$ & $\phi_{sr}$ & $\phi_{rs}$ & $\varphi_{sr}$ & $\varphi_{rs}$ \\
  \midrule
  $\mathrm{N_2}$--O & 0.62692297 & 1.63490660 & 0.98545192 & 1.09942965 \\
  $\mathrm{N_2}$--$\mathrm{O_2}$ & 0.98410494 & 1.01820221 & 0.96874102 & 1.04064705 \\
  O--$\mathrm{O_2}$ & 1.55631819 & 0.65261919 & 1.12988091 & 1.03888446 \\
  \bottomrule
 \end{tabular}
\end{table}

\section{Collision adjoint operator}\label{app:adjoint_details}

We derive the collision contribution to the multispecies adjoint equations from the first variation of the Lagrangian. The variations of the target distributions and relaxation times are first expressed in terms of the species macroscopic variables and then in terms of the distribution perturbations $\delta f_s$. Substituting these relations into $\delta_{\bm f}\mathcal L$ yields the collision terms in the adjoint equations.

\subsection{Variation of the collision term}\label{app:adjoint_formulation}

Taking the first variation of the collision term in Eq.~\eqref{eq:adjoint_lagrangian} gives
\begin{equation}
 \delta\mathcal C_r
 =\sum_{j=1}^{N_{\mathrm{sp}}}\left[
 \frac{\delta g_{rj}-\delta f_r}{\tau_{rj}}
 -\frac{g_{rj}-f_r}{\tau_{rj}^{\,2}}\,\delta\tau_{rj}
 \right].
\label{eq:collision_linearization}
\end{equation}

The target distributions and relaxation times depend on the species variables
$\bm W_s=(\rho_s,\bm u_s^{\mathsf T},T_s,\bm q_s^{\mathsf T})^{\mathsf T}$.
Their variations are
\begin{equation}
 \delta g_{ij}
 =\sum_{s=1}^{N_{\mathrm{sp}}}
 \left(\frac{\partial g_{ij}}{\partial\bm W_s}\right)^{\mathsf T}\delta\bm W_s,
 \qquad
 \delta\tau_{ij}
 =\sum_{s=1}^{N_{\mathrm{sp}}}
 \left(\frac{\partial\tau_{ij}}{\partial\bm W_s}\right)^{\mathsf T}\delta\bm W_s.
\label{eq:adjoint_chain_rule}
\end{equation}
The derivatives with respect to $\bm W_s$ are column vectors. Only the terms with $s=i$ or $s=j$ contribute; the intra-species collisions case has a single term.

\subsection{Moment representation of the collision adjoint}\label{app:adjoint_collision}

Varying the moments in Eq.~\eqref{eq:species_moments} gives
\begin{equation}
\begin{aligned}
\left(\delta\rho_s,\ \rho_s\delta\bm u_s,\ \rho_s\delta T_s \right) = \int_{\mathbb R^3}\left(1,\ \bm c_s,\ \frac{m_s|\bm c_s|^2}{3k_B}-T_s\right)\delta f_s\,\mathrm d\bm\xi.
\end{aligned}
\label{eq:adjoint_primitive_variations}
\end{equation}
Since $\delta\bm c_s=-\delta\bm u_s$, the heat-flux variation is
\begin{equation}
 \delta\bm q_s
 =\int_{\mathbb R^3}\frac{|\bm c_s|^2}{2}\bm c_s\,\delta f_s\,\mathrm d\bm\xi
 -\left(\bm\Pi_s+\frac32p_s\bm I\right)\delta\bm u_s.
\label{eq:adjoint_heat_flux_variation}
\end{equation}
These relations give the moment weights used in Eq.~\eqref{eq:mixture_adjoint}:
\begin{equation}
 \delta\bm W_s
 =\int_{\mathbb R^3}\bm K_s(\bm\xi)\,\delta f_s(\bm\xi)\,\mathrm d\bm\xi,
 \qquad
 \bm K_s(\bm\xi)=
 \begin{pmatrix}
  1\\[2pt]
  \bm c_s/\rho_s\\[2pt]
  \bigl(m_s|\bm c_s|^2/(3k_B)-T_s\bigr)/\rho_s\\[2pt]
  \dfrac{|\bm c_s|^2}{2}\bm c_s
  -\dfrac{1}{\rho_s}\bigl(\bm\Pi_s+\tfrac32p_s\bm I\bigr)\bm c_s
 \end{pmatrix}.
\label{eq:adjoint_moment_kernel}
\end{equation}

Multiplying Eq.~\eqref{eq:collision_linearization} by $\phi_r$, integrating over velocity, and summing over species yields
\begin{equation}
\begin{aligned}
 \sum_i\int_{\mathbb R^3}\phi_i\,\delta\mathcal C_i\,\mathrm d\bm\xi
 ={}&-\sum_{i,j}\int_{\mathbb R^3}\frac{\phi_i}{\tau_{ij}}\,\delta f_i\,\mathrm d\bm\xi\\
 &+\sum_s\delta\bm W_s^{\mathsf T}
 \sum_{i,j}\int_{\mathbb R^3}\phi_i
 \left[
  \frac{1}{\tau_{ij}}\frac{\partial g_{ij}}{\partial\bm W_s}
  -\frac{g_{ij}-f_i}{\tau_{ij}^{\,2}}
   \frac{\partial\tau_{ij}}{\partial\bm W_s}
 \right]\,\mathrm d\bm\xi.
\end{aligned}
\label{eq:adjoint_collision_pairing}
\end{equation}
After substituting Eq.~\eqref{eq:adjoint_moment_kernel}, the coefficient of each $\delta f_s$ is the right-hand side of Eq.~\eqref{eq:mixture_adjoint}. Integration by parts of the transport term then gives the adjoint equation from $\delta_{\bm f}\mathcal L=0$.

The target derivatives follow from Eqs.~\eqref{eq:mixture_target}--\eqref{eq:pair_states}, including the state dependence of the pair temperature and exchange coefficients in Eqs.~\eqref{eq:pair_temperature}--\eqref{eq:exchange_coefficients}. For the constant transport calibration parameters used here,
\begin{equation}
 \delta\tau_{ij}
 =\tau_{ij}\left[
 (\omega_i-1)\frac{\delta T_i}{T_i}
 -\frac{\delta\rho_j}{\rho_j}\right],
 \qquad
 \delta\widehat{\bm q}_{ij}
 =(1-\mathrm{Pr}_{ij})\,\delta\bm q_i.
\label{eq:adjoint_relaxation_variation}
\end{equation}

\section{Kinetic boundary conditions for primal and adjoint equations}\label{app:boundary_conditions}\label{subsec:wall_model}

This appendix describes how the reflected molecular distribution is determined from the incident distribution at the wall. The corresponding adjoint boundary condition is then derived from the boundary terms in the variation of the Lagrangian.

\subsection{Kinetic boundary conditions}\label{app:matching_boundary}

At each surface point, let $\bm e_{t_1}$ and $\bm e_{t_2}$ be orthonormal tangent vectors, with molecular velocity components $\xi_{t_i}=\bm\xi\cdot\bm e_{t_i}$. The superscripts $+$ and $-$ denote $\xi_n>0$ and $\xi_n<0$, respectively; at the wall these correspond to incident and reflected molecules. The reflected distribution takes an anisotropic Gaussian form:
\begin{equation}
 f_s^{-}(\bm\xi)
 =\frac{F_s}{2\pi\theta_{n,s}\theta_{t,s}}
 \exp\!\left[-\frac{\xi_n^2}{2\theta_{n,s}}
 -\frac{(\xi_{t_1}-v_{1,s})^2+(\xi_{t_2}-v_{2,s})^2}{2\theta_{t,s}}\right],
 \qquad \xi_n<0.
\label{eq:gaussian_wall}
\end{equation}
Here $v_{1,s}$ and $v_{2,s}$ are the tangential drift velocities, $\theta_{n,s}$ and $\theta_{t,s}$ are the normal and tangential thermal parameters, and $F_s$ is the incident mass flux,
\begin{equation}
 F_s=\int_{\xi_n>0}\xi_n f_s^{+}\,\mathrm d\bm\xi
 =\int_{\xi_n<0}|\xi_n|f_s^{-}\,\mathrm d\bm\xi.
\label{eq:wall_half_moments}
\end{equation}
The tangential momentum and normal and tangential energy fluxes are obtained from the same half-space integrals with weights $\xi_{t_1}$, $\xi_{t_2}$, $\xi_n^2/2$, and $(\xi_{t_1}^2+\xi_{t_2}^2)/2$, respectively. Evaluating the reflected fluxes using Eq.~\eqref{eq:gaussian_wall} and imposing the CL moment relations~\cite{cercignani1971wall,lord1991extensions} gives four equations:
\begin{equation}
\begin{aligned}
 v_{1,s}
 &=\frac{1-\alpha_t}{F_s}\int_{\xi_n>0}
 \xi_n\xi_{t_1}f_s^{+}\,\mathrm d\bm\xi,\\
 v_{2,s}
 &=\frac{1-\alpha_t}{F_s}\int_{\xi_n>0}
 \xi_n\xi_{t_2}f_s^{+}\,\mathrm d\bm\xi,\\
 \theta_{n,s}
 &=\frac{1-\alpha_n}{2F_s}\int_{\xi_n>0}
 \xi_n^3f_s^{+}\,\mathrm d\bm\xi+\alpha_n\theta_{w,s},\\
 \theta_{t,s}+\frac{v_{1,s}^2+v_{2,s}^2}{2}
 &=\frac{1-\alpha_E}{2F_s}\int_{\xi_n>0}
 \xi_n(\xi_{t_1}^2+\xi_{t_2}^2)f_s^{+}\,\mathrm d\bm\xi
 +\alpha_E\theta_{w,s}.
\end{aligned}
\label{eq:wall_matching}
\end{equation}
Here $\theta_{w,s}=k_BT_w/m_s$ and $\alpha_E=\alpha_t(2-\alpha_t)$. Given $f_s^{+}$, $T_w$, $\alpha_t$, and $\alpha_n$, these relations determine the four parameters and hence the reflected distribution $f_{b,s}=f_s^{-}$ in Eq.~\eqref{eq:gaussian_wall}.

\subsection{Adjoint boundary conditions}\label{app:adjoint_wall_boundary}

For the adjoint problem, $\phi_s^-$ is supplied by the interior adjoint solution. The drag objective, the kinetic transport term, and the wall boundary constraint contribute $\xi_n\xi_x$, $\xi_n\phi_s^-$, and $\lambda_s$, respectively, to the coefficient of $\delta f_s^-$ in $\delta_{\bm f}\mathcal L$. Setting their sum to zero gives
\begin{equation}
 \lambda_s(\bm\xi)=-\xi_n (\phi_s^{-}(\bm\xi)+\xi_x),
 \qquad \xi_n<0.
\label{eq:wall_boundary_multiplier}
\end{equation}
Here $\xi_x=\bm\xi\cdot\bm e_x$. 
Substituting the variations of Eqs.~\eqref{eq:gaussian_wall} and \eqref{eq:wall_matching} and setting the coefficient of $\delta f_s^{+}$ to zero yields
\begin{equation}
 \phi_s^{+}(\bm\xi)=-\xi_x
 +\frac{1}{\xi_n}\int_{\xi_n'<0}\lambda_s(\bm\xi')
 \frac{\delta f_s^{-}(\bm\xi')}{\delta f_s^{+}(\bm\xi)}
 \,\mathrm d\bm\xi',
 \qquad \xi_n>0.
\label{eq:adjoint_matching_wall}
\end{equation}
For $\xi_n>0$ and $\xi_n'<0$, differentiating Eqs.~\eqref{eq:gaussian_wall} and \eqref{eq:wall_matching} gives
\begin{equation}
\begin{aligned}
 &\frac{\delta f_s^{-}(\bm\xi')}{\delta f_s^{+}(\bm\xi)}
 =\frac{\xi_n f_s^{-}(\bm\xi')}{F_s}
 \\
 &\quad\times\Bigg\{1+\sum_{i=1}^{2}
 \frac{(\xi_{t_i}'-v_{i,s})\bigl[(1-\alpha_t)\xi_{t_i}-v_{i,s}\bigr]}{\theta_{t,s}}
 \\[3pt]
 &\qquad+\left(\frac{\xi_n'^2}{2\theta_{n,s}^{2}}-\frac{1}{\theta_{n,s}}\right)
 \left[\frac{1-\alpha_n}{2}\xi_n^2-\theta_{n,s}+\alpha_n\theta_{w,s}\right]
 \\[3pt]
 &\qquad+\left[\frac{1}{2\theta_{t,s}^{2}}\sum_{i=1}^{2}(\xi_{t_i}'-v_{i,s})^2
 -\frac{1}{\theta_{t,s}}\right]
 \left[\frac12\sum_{i=1}^{2}
 \bigl((1-\alpha_t)\xi_{t_i}-v_{i,s}\bigr)^2-\theta_{t,s}+\alpha_E\theta_{w,s}\right]\Bigg\}.
\end{aligned}
\label{eq:wall_reflection_derivative}
\end{equation}

For fully diffuse reflection ($\alpha_t=\alpha_n=1$), the derivative simplifies to
\begin{equation}
 \frac{\delta f_s^{-}(\bm\xi')}{\delta f_s^{+}(\bm\xi)}
 =\frac{\xi_n}{F_s}f_s^{-}(\bm\xi').
\label{eq:diffuse_reflection_derivative}
\end{equation}



\bibliographystyle{elsarticle-num}

\bibliography{ref}

\end{document}